\documentclass[twocolumn,amsmath,amssymb,longbibliography,aps,prb,floatfix]{revtex4-2}
\usepackage{natbib}
\usepackage{graphicx} 
\usepackage{amssymb} 
\usepackage{amsfonts} 
\usepackage{mathtools}
\usepackage{siunitx}
\usepackage{amsmath}
\usepackage{bm}
\usepackage{color,soul}
\usepackage{hyperref}
\usepackage{float}
\usepackage{csquotes}
\usepackage{lipsum}
\usepackage{color,soul}

\usepackage{dcolumn}
\usepackage{bm}
\allowdisplaybreaks 
\hypersetup{colorlinks=true, urlcolor=blue, citecolor=blue}
\usepackage[dvipsnames]{xcolor}

\newcommand{\vk}{\mathbf{k}}
\newcommand{\Id}{\mathbf{I}}

\begin{document}
\preprint{APS}
\title{Long-range condensate interference in unconventional superconductors}
\author{Subhojit Roy$^{1,2,3,7}$, Andreas Kreisel$^{1,2,3,5,6}$, Aman Sardwal$^{1,2,3}$, J. Sidhu$^{4}$, Brian M. Andersen$^{5}$, P. J. Hirschfeld$^{4}$ and Shantanu Mukherjee$^{1,2,3}$}
\affiliation{$^1$Department of Physics, Indian Institute of Technology Madras, Chennai-600036, India\\
$^2$Center for Atomistic Modelling and Materials Design, IIT Madras, Chennai-600036, India\\
$^3$Quantum Centres in Diamond and Emergent Materials (QCenDiem)-Group, IIT Madras, Chennai-600036, India\\
$^4$Department of Physics, University of Florida, Gainesville, FL 32611, USA\\
$^5$Niels Bohr Institute, University of Copenhagen, DK-2100 Copenhagen, Denmark\\
$^6$Department of Physics and Astronomy, Uppsala University, Box 524, 751 20 Uppsala, Sweden\\
$^7$Institute for Theoretical Physics, University of Regensburg, Regensburg, Germany
}
\begin{abstract}
Motivated by long-range changes observed in the tunneling spectrum near twin boundaries in FeSe, we study a simple microscopic model with competing onsite \(s\)-wave and nearest-neighbor \(d\)-wave pairing.  In the homogeneous tetragonal system the two channels can form a narrow time-reversal-symmetry-breaking \(s\pm id\) region, while orthorhombicity favors a real \(s\pm d\) combination.  We solve the (110) twin-boundary problem self-consistently using a recursive Green-function method that allows us to isolate a single twin in systems containing several thousand two-sublattice unit cells of the effective one-dimensional chain.  The twin connects bulk domains with opposite signs of the \(d\)-wave component relative to the onsite \(s\)-wave component.  Near the twin the order parameter acquires an imaginary component, and the relative phase  between $d$ and $s$ passes through \(90^{\circ}\).  The onsite \(s\)-wave amplitude and the relative phase recover on distinct long length scales, whereas the \(d\)-wave amplitude is dominated by a much shorter core near the twin and does not yield an equally robust long recovery scale.  The local density of states is also reshaped near the twin. The bulk-like V-shaped spectrum becomes more rounded and develops finite-energy structure. This is consistent with a local evolution from a nodal real \(s\pm d\) state toward a nodeless but strongly anisotropic complex \(s\pm id\) state.  These results provide a microscopic route to long-range condensate textures and spectral reconstruction near twin boundaries.
\end{abstract}
\maketitle

\section{Introduction}

A local perturbation to a superconductor changes the order parameter over a characteristic coherence length \(\xi\).  Shorter oscillations on the scale of the Fermi wavelength can also occur, but in  most situations the coherence length is the main scale that controls the spatial recovery of the condensate.  In weak-coupling BCS theory one expects roughly \(\xi\sim \hbar v_F/\Delta\), where \(v_F\) is the Fermi velocity and \(\Delta\) is the superconducting gap.  In nodal superconductors this simple picture is modified because \(\Delta_{\mathbf{k}}\) becomes small near the nodes, which can produce strongly nonlocal response \cite{kosztin1997nonlocal,Roising2024}.

A second complication appears when more than one superconducting component is important. If the energy cost of changing a competing superconducting component becomes small---often described as the corresponding mode becoming soft---its amplitude or relative phase can recover over a much longer distance.  In particular, close to a transition involving a competing superconducting state, this secondary length scale can become very large \cite{Carlstrom2011}.  Similar ideas were discussed for \(s\pm id\) and \(d+id'\) states at cuprate surfaces and junctions \cite{Matsumoto1995,Sigrist1995,Fogelstrom1997,Covington1997,stefanakis2001critical,kuboki1996proximity}, and for nearly degenerate bulk pairing states in Sr$_2$RuO$_4$ \cite{Astrid1,Astrid2}.

Twin boundaries provide a useful setting in which to look for this physics. A Ginzburg--Landau analysis by Sigrist \textit{et al.} showed that an orthorhombic twin separating two real \(s\pm d\) bulk states can become locally complex and break time-reversal symmetry near the boundary \cite{sigrist1996influence}.  Feder \textit{et al.} later found related time-reversal-symmetry-breaking twin-boundary states in a self-consistent Bogoliubov--de Gennes calculation of an extended Hubbard model \cite{feder1997twin}.  Twin boundaries in orthorhombic \(s\pm d\) superconductors were also analyzed within quasiclassical theory \cite{Zhitomirsky1997,Belzig1998}.  Watashige \textit{et al.} brought this idea to FeSe. There, the tunneling spectrum changes over a surprisingly long distance from a twin boundary: it is V-shaped far from the boundary, reflecting the nodes of the bulk FeSe order parameter, and becomes much more U-shaped close to it \cite{watashige2015evidence,Sprau,song2011direct}.  They also found that nearby twins enhance the spectral signature between the twins, and interpreted the effect as the formation of a time-reversal-symmetry-breaking \(s\pm id\) state near the boundaries, based on a model order-parameter profile, quasiclassical LDOS calculations, and a Ginzburg--Landau analysis.  Twin boundaries were also found to affect the gap in FeSe films \cite{Song2012} and bulk crystals \cite{SongSY2025}, and laser photoemission finds the gap nodes lifted in multi-domain samples \cite{Hashimoto2018}.  More recent \(\mu\)SR measurements on FeSe$_{1-x}$S$_x$ have reported broken time-reversal symmetry in parts of the superconducting phase diagram \cite{matsuura2023two,Andersenreview}.  These results motivate a microscopic study of how a twin generates a complex order-parameter texture and, in particular, what sets its long spatial scale.

\begin{figure}
    \includegraphics[width=\columnwidth]{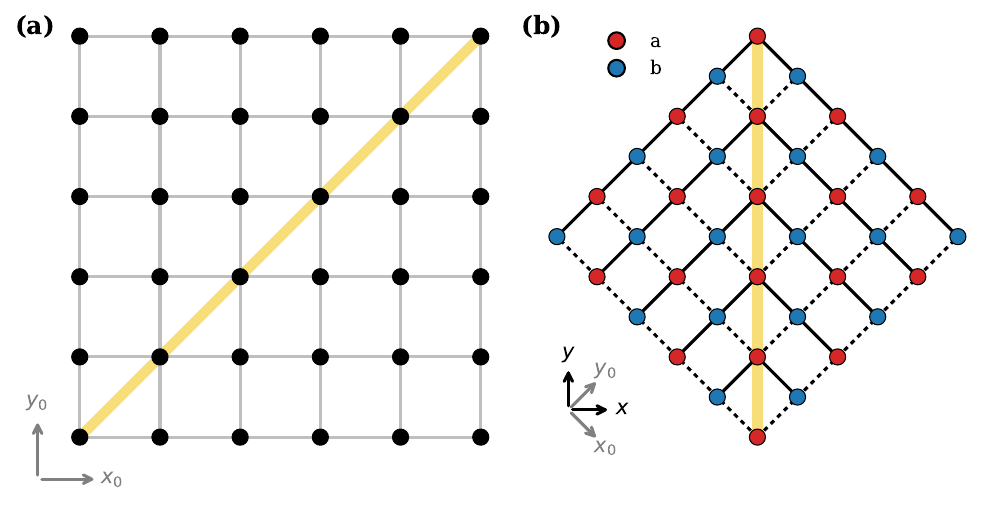}
    \caption{Schematic of the lattice geometry. (a) Tetragonal square lattice with crystal axes \(x_0\) and \(y_0\); the yellow line marks the twin boundary. (b) Rotated computational frame in which \(x\) is perpendicular and \(y\) is parallel to the twin boundary.  The two sub-lattices labeled a and b provide the new two-sublattice unit cell.  Orthorhombicity is represented by alternating hoppings \(t+\delta\) and \(t-\delta\), which interchange abruptly at the twin boundary.
}
    \label{fig:1_lattice}
\end{figure}

Several anisotropic even-parity superconducting pairing states have been proposed for FeSe~
\cite{Mukherjee2015, KreiselOrbSel,Kreisel_review}.
Our aim here is not to determine the pairing mechanism of FeSe. Instead, we use a simple one-band model with competing onsite \(s\)-wave and nearest-neighbor \(d\)-wave attraction to identify the length scales that can appear near a twin boundary  due to a soft subdominant order parameter component.

We first establish the homogeneous phase diagram.  In tetragonal symmetry a narrow \(s\pm id\) region appears where the two pairing channels compete. Orthorhombicity mixes the two components already at quadratic order and favors a real \(s\pm d\) bulk state.  Here \(\pm\) denotes the relative sign of the \(d\)-wave and onsite \(s\)-wave components, which is fixed by the orthorhombic domain; in the complex \(s\pm id\) state it distinguishes the two time-reversed partners.  We then compare two kinds of extended inhomogeneity: a line of impurities and a crystallographic twin.  We calculate the impurity-line profile using the conventional
self-consistent Bogoliubov--de Gennes method.  For the twin boundary, where the recovery extends over much larger distances,
we instead use an embedded recursive Green-function method (ERGF).  A finite superconducting region containing the twin is self-consistently evaluated and connected to semi-infinite homogeneous domains on both sides.  This removes the second twin that would otherwise be required by periodic boundary conditions and allows us to follow the recovery over several thousand two-sublattice unit cells.

A Ginzburg--Landau treatment by Sigrist \textit{et al.}~\cite{sigrist1996influence}
 studied the long recovery scales close to $T_c$, whereas our microscopic calculations are
performed at $T=0$.   However, the GL theory  is useful to understand why
several recovery lengths can appear and why one of them can become very
long.
These
lengths are obtained directly from the self-consistent low-temperature
profiles.

Previous work has also suggested that a complex, time-reversal-symmetry-breaking
state can form near a twin boundary.  Feder \textit{et al.} demonstrated this
within a microscopic BdG calculation containing two twin boundaries.  Here
we remove the second twin and follow both the gap amplitudes and their
relative phase over much larger distances into the homogeneous
orthorhombic domains.  We also calculate the LDOS from the same
self-consistent state, providing a microscopic counterpart to the
phenomenological interpretation of the FeSe measurements by Watashige
\textit{et al.}

The single-twin results reveal two distinct long recovery scales.  The onsite \(s\)-wave amplitude and the relative \(s\)-\(d\) phase both develop long exponential tails, but their dependence on the pairing interaction is different. For the parameters studied here, the extracted scales  reveal recovery lengths reaching approximately 414 and 225 two-sublattice unit cells for the relative phase and onsite $s$-wave amplitude, respectively. The spatial recovery is well described by a short and a long exponential contribution; the long component defines the recovery lengths quoted in the main text. However, we find the coherence (or recovery) length is not so well described for the \(d\)-wave amplitude whose spatial profile shows a localized variation near the twin boundary only. Near the same twin, the low-energy LDOS changes from the bulk-like V-shaped form to a more rounded spectrum with additional finite-energy structure, similar to the evolution observed in FeSe~\cite{watashige2015evidence}. The present one-band model reproduces the strong suppression of low-energy quasiparticle spectral weight near the twin boundary, consistent with a nodeless but strongly anisotropic gap. The comparison with FeSe is nevertheless qualitative, since the present model does not incorporate the multiband electronic structure and material-specific gap anisotropy of FeSe.

The paper is organized as follows.  Section~\ref{sec:model} introduces the model and the direct BdG and recursive Green-function methods.  Section~\ref{sec:results} discusses the homogeneous phase diagram, the line-impurity comparison, and the isolated twin-boundary results.  Section~\ref{sec:conclusions} summarizes the main conclusions.  Appendix~\ref{app_a} gives the reduction to an effective one-dimensional BdG problem, Appendix~\ref{app_ERGF} describes the self-consistent recursive Green-function method and discusses its implementation, Appendix~\ref{app_gl} gives a weak-coupling Ginzburg--Landau analysis of the amplitude and relative-phase recovery modes, and Appendix~\ref{app_coherence} describes how the low-temperature recovery lengths are extracted from the ERGF profiles.

\section{Model and Methodology}
\label{sec:model}

We consider the following two-dimensional mean-field Hamiltonian on a square
lattice:

\begin{equation}
\begin{aligned}
H ={}&
-\sum_{ij,\sigma} t_{ij}\,
c_{i\sigma}^{\dagger}c_{j\sigma}
-\mu\sum_{i,\sigma}c_{i\sigma}^{\dagger}c_{i\sigma}
\\
&+\frac{1}{2}\sum_{ij}
\left[
\Delta_{ij}
\left(
c_{i\uparrow}^{\dagger}c_{j\downarrow}^{\dagger}
-c_{i\downarrow}^{\dagger}c_{j\uparrow}^{\dagger}
\right)
+\mathrm{H.c.}
\right].
\end{aligned}
\label{eq:hamiltonian}
\end{equation}

Here, $c^\dagger_{i\sigma}$ ($c_{i\sigma}$) creates (annihilates) an electron with spin $\sigma$ at lattice
site $i$, $t_{ij}=t_{ji}^{*}$ denotes the hopping amplitude, and $\mu$ is the chemical potential. The sums over $i,j$
include all ordered pairs of sites, and the spin-singlet pairing field satisfies $\Delta_{ij}=\Delta_{ji}$.
The onsite component $\Delta_{ii}\equiv\Delta_{s,i}$ describes $s$-wave pairing, while the nearest-neighbor
components represent bond pairing in the $d_{x_0^2-y_0^2}$ channel. The pairing fields are
determined self-consistently from a separable interaction $V_{\vk\vk'}=V_s+V_d f_d(\vk)f_d(\vk')$,
where $V_s$ and $V_d$ are attractive coupling constants and $f_d(\vk)=\cos k_{x_0}-\cos k_{y_0}$.
The $d_{x_0^2-y_0^2}$ symmetry is implemented through opposite signs of the bond order parameters along the
crystallographic $x_0$ and $y_0$ directions, as detailed in Appendix~\ref{app_a}.  

For the twin-boundary problem, where the line
defect is along the $[110]$ direction, we use a rotated
coordinate system in which $x$ is perpendicular to the
twin boundary (TB) and $y$ is parallel to it, as shown
in Fig.~\ref{fig:1_lattice}~\cite{AndersenFT,AndersenJos,Graser2010}.
Since translational symmetry is preserved along the TB,
we Fourier transform only along $y$,
\begin{equation}
c^\alpha_{m,i_y,\sigma}
=\frac{1}{\sqrt{N_{k_y}}}
\sum_{k_y}e^{-ik_y i_y}
c^\alpha_{m,\sigma}(k_y),
\label{eqn:main_ft}
\end{equation}
where $m$ and $i_y$ label the unit cells along the
$x$ and $y$ directions, respectively, and $\alpha=a,b$
denotes the two sublattices of the rotated unit cell.
Here $N_{k_y}$ is the number of unit cells along the $y$
direction and $k_y$ is the conserved momentum parallel
to the TB. This transformation maps the two-dimensional
problem onto the effective zigzag chain discussed in
Refs.~\cite{AndersenFT,Andersenzeropi}.

The effective one-dimensional Hamiltonian is

\begin{equation}
\begin{aligned}
H_{\mathrm{1D}}={}&
\sum_{k_y}\Bigg\{
\sum_{i\ne j,\sigma}
T_{ij}(k_y)c^\dagger_{i\sigma}(k_y)c_{j\sigma}(k_y)
\\
&-\mu\sum_{i,\sigma}
c^\dagger_{i\sigma}(k_y)c_{i\sigma}(k_y)
\\
&+\sum_i\left[
\Delta_{s,i}c^\dagger_{i\uparrow}(k_y)
c^\dagger_{i\downarrow}(-k_y)
+\mathrm{H.c.}
\right]
\\
&+\sum_{i\ne j}\left[
D_{ij}(k_y)c^\dagger_{i\uparrow}(k_y)
c^\dagger_{j\downarrow}(-k_y)
+\mathrm{H.c.}
\right]
\Bigg\}.
\end{aligned}
\label{eq:effective_hamiltonian}
\end{equation}

Here $i$ and $j$ label the sites of the effective
one-dimensional zigzag chain, with $i=a_m$ and $i=b_m$
denoting the two sublattice sites in the $m$th unit cell. The quantities \(T_{ij}(k_y)\) and \(D_{ij}(k_y)\) denote the nearest-neighbor hopping and bond-pairing matrix elements, respectively, while \(\Delta_{s,i}\) is the onsite \(s\)-wave pairing amplitude. The sums over \(i,j\) include all ordered site pairs, with only nearest-neighbor matrix elements retained. Their explicit forms, the corresponding Bogoliubov--de Gennes (BdG) equation, the electronic density, and the superconducting gap equation, which are solved self-consistently, are given in Appendix~\ref{app_a}.  In the discussion below, direct BdG diagonalization and a recursive
Green-function (RGF) method are used to solve the same mean-field equations. 
For periodic calculations the chemical potential is adjusted to keep the mean
density fixed at $\langle n\rangle=0.7$,  which places the system close to, but not inside, the $s\pm id$ phase in the 2-twin configuration studied below.

The long recovery lengths near a twin boundary require much larger systems, 
making direct self-consistent BdG diagonalization computationally expensive. 
For these calculations we evaluate the same observables from the Green function
\begin{equation}
G(z,k_y)=\left[z\Id-H_{\mathrm{BdG}}(k_y)\right]^{-1},
\label{eqn:main_green}
\end{equation}
where $H_{\mathrm{BdG}}(k_y)$ is the matrix in Eq.~\eqref{eq_bdg_matrix},
$z$ is a complex frequency, and $\Id$ is the identity matrix. 
The RGF method is a Green-function implementation of the self-consistent 
BdG mean-field theory: it evaluates the Nambu--Gor'kov propagator directly rather 
than constructing Bogoliubov quasiparticle eigenstates.  After the
Fourier transform, the BdG matrix has only nearest-cell couplings along $x$.
We group one $a$ site and one $b$ site into a two-sublattice unit cell of the effective
one-dimensional chain.  Each unit cell $m$ then carries a $4\times4$ Nambu block
$\mathcal{A}_m$, coupled to the next cell by $\mathcal{V}_m$ (see Appendix~\ref{app_ERGF}). 
For each cell $m$, the recursion first constructs two auxiliary Green
functions.  The quantity $g_m^L$ describes cell $m$ when it is connected
to all cells to its left, while $g_m^R$ describes the same cell when it is
connected to all cells to its right.  Combining these two contributions
gives the local Green-function block of cell \(m\) in the complete chain,

\begin{align}
&G_{mm}(z,k_y)
=
\left[
z\Id_4-\mathcal{A}_m-\Sigma_m^L-\Sigma_m^R
\right]^{-1},
\notag\\
&\Sigma_m^L
=
\mathcal{V}_{m-1}^{\dagger}g_{m-1}^{L}\mathcal{V}_{m-1},
\qquad
\Sigma_m^R
=
\mathcal{V}_{m}g_{m+1}^{R}\mathcal{V}_{m}^{\dagger}.
\label{eqn:main_rgf_local}
\end{align}

The same recursion also gives the Green functions connecting neighboring
cells, $G_{m,m+1}$ and $G_{m+1,m}$.  Their anomalous components provide
the pair correlations needed to update the bond order parameters in the
next self-consistency iteration.
The connected functions $g^L$ and $g^R$ are generated by forward and backward
sweeps.  Since only $4\times4$ matrices are inverted at each step, the spatial
work at fixed $(z,k_y)$ grows linearly with the number of cells
\cite{LeeFisher1981,Datta1995,LewenkopfMucciolo2013}.  The nearest-cell blocks needed for the
bond gap are reconstructed in the same sweep. The full recursion is given in
Appendix~\ref{app_ERGF}.

We use the recursive method in two geometries.  First, for a periodic system
with two TBs we cut one cell-to-cell bond, solve the resulting open chain
recursively, and then restore the missing periodic bond exactly by coupling
the two endpoint cells.  Since the endpoint subspace contains only eight
Nambu components, this final step requires only one additional
$8\times8$ matrix inversion.  We refer to this as the exact cyclic recursive
Green-function (ECRGF) method.

The isolated single-TB calculations used in Figs.~\ref{fig:single_twin_profiles}--\ref{fig:twin_current} are performed
with a finite self-consistent region $C$ embedded between two
semi-infinite homogeneous domains (ERGF).  The Green function of the central
region is
\begin{equation}
G_C(z,k_y)=
\left[
 z\Id-H_C(k_y)-\Sigma_L(z,k_y)-\Sigma_R(z,k_y)
\right]^{-1},
\label{eqn:main_embedded_green}
\end{equation}
where $H_C$ is the BdG matrix of the finite region and $\Sigma_L$ and
$\Sigma_R$ account for particles propagating from \(C\) into the semi-infinite 
homogeneous domains and back. These
self-energies are obtained from the surface Green functions of the
semi-infinite domains using the iterative method of
L\'opez-Sancho \textit{et al.}~\cite{LopezSancho1984,LopezSancho1985}.
The surface Green functions are used only to represent the effect of the
infinitely extended domains; the embedded system therefore contains no
physical surface at either end of $C$.  All cells in $C$ remain
self-consistent, and the region is chosen sufficiently long that its
outer cells recover the corresponding homogeneous bulk state.  This
construction removes the second TB that is unavoidable in a periodic
supercell.

At $T=0$, the densities and anomalous averages entering the
self-consistency equations are obtained from $G(i\omega,k_y)$ by
integrating over positive imaginary frequencies.  To perform this
integral numerically, the infinite frequency range is mapped to the
finite interval $0\leq u<1$ through
\begin{equation}
\omega=\omega_0\frac{u}{1-u}.
\end{equation}
This transformation retains the full range
$0\leq\omega<\infty$ without introducing a high-frequency cutoff.
The resulting finite-interval integral is evaluated using a discrete
set of frequency points; we use $N_\omega=36$ and
$\omega_0=|t|$ in the calculations presented here.  Further details of
the imaginary-frequency integration, recursive construction, and
semi-infinite embedding are given in Appendix~\ref{app_ERGF}.

In the orthorhombic system, the hopping parameters $(t+\delta)$ and
$(t-\delta)$ on adjacent crystal bonds are interchanged across the TB, as
shown in Fig.~\ref{fig:1_lattice}.  The corresponding homogeneous
normal-state dispersion is
\begin{equation}
H_{0}(\mathbf{k})
=
-2\left[
(t+\delta)\cos k_{x_0}
+(t-\delta)\cos k_{y_0}
\right],
\label{eqn:h0}
\end{equation}
where the explicit $\mathbf{k}$ dependence distinguishes $H_0$ from the
second-quantized Hamiltonian in Eq.~\eqref{eq:hamiltonian}. We define $\xi_{\mathbf{k}}=H_0(\mathbf{k})-\mu$ as the band energy measured from the chemical potential.  We take $t>0$, use $|t|$ as
the energy unit, and set $\hbar=k_B=1$ in the numerical calculations.  Unless stated otherwise, the calculations use
$\langle n\rangle=0.7$, $|\delta/t|=0.05$, $T=0$, and $|V_s|/|t|=1$.  No
independent extended-$s$ interaction is included.  In the embedded single-TB
calculation the homogeneous leads fix $\mu$ and the asymptotic density, while
the density near the TB is allowed to relax.  The large-system calculations
use self-consistent regions containing up to $N_c=4000$ two-sublattice unit cells.  All distances quoted below in ``cells'' refer to this cell coordinate unless stated otherwise.

\begin{figure}
    \includegraphics[width=\columnwidth]{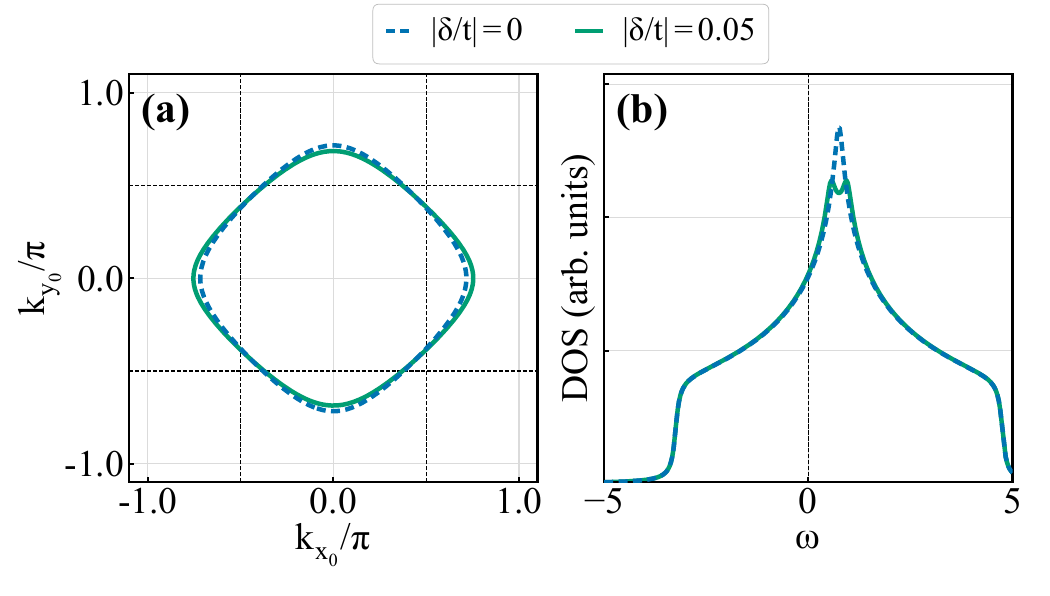}
    \caption{(a) Fermi surface and (b) density of states (DOS) for the undistorted tetragonal system (\(\delta/t=0\), dashed lines) and the orthorhombic system (\(|\delta/t|=0.05\), solid lines).  Energies are measured in units of \(|t|\).
    }
    \label{fig_3:fs_ldos}
\end{figure}
\section{Numerical Results and Discussion}
\label{sec:results}
\subsection{Homogeneous system}

In the one-band model introduced in Sec.~\ref{sec:model}, we consider two superconducting
pairing interactions: an on-site interaction $V_s$
and a nearest-neighbor
interaction $V_d$. These give rise to a gap function of the form
\begin{equation}
    \Delta(\vk)
    =
    \Delta_s + 2\Delta_d f_d(\vk),
    \qquad
    f_d(\vk) = \cos k_{x_0} - \cos k_{y_0} .
\end{equation}

In the tetragonal $D_{4h}$ phase, the on-site $s$-wave component
$\Delta_s$ transforms according to the $A_{1g}$ irreducible representation.
The $d_{x_0^2-y_0^2}$-wave component $\Delta_d$, the projected $d$-wave bond pairing amplitude,
belongs to the $B_{1g}$ representation. The factor of two in the gap function arises because each
site has two bonds along $x_0$ and two along $y_0$. Within the weak-coupling microscopic model
considered here, the stable solutions are a pure $s$-wave state,
a pure $d$-wave state, or, in the region where the two channels
compete, a time-reversal-symmetry-breaking $s\pm id$ state.

If nearest-neighbor pairing is allowed in the even-parity sector, an
extended-$s$ component proportional to
\begin{equation}
    f_{s'}(\vk) = \cos k_{x_0} + \cos k_{y_0}
\end{equation}
is also symmetry allowed and transforms as $A_{1g}$. In the present work,
however, we retain a pairing interaction only in the \(d\)-wave part of the nearest-neighbor channel.
Although no independent extended-\(s\) pairing interaction is included, an extended-\(s\) anomalous pair amplitude 
can still be induced. In the tetragonal system it has the same \(A_{1g}\) symmetry as the onsite \(s\)-wave component, 
while in the orthorhombic system the reduced symmetry also allows mixing with the \(d_{x_0^2-y_0^2}\) component. 
We therefore treat the extended-\(s\) contribution as an induced pair amplitude rather than as an independent self-consistent gap.

\begin{figure}
   \includegraphics[width=\columnwidth]{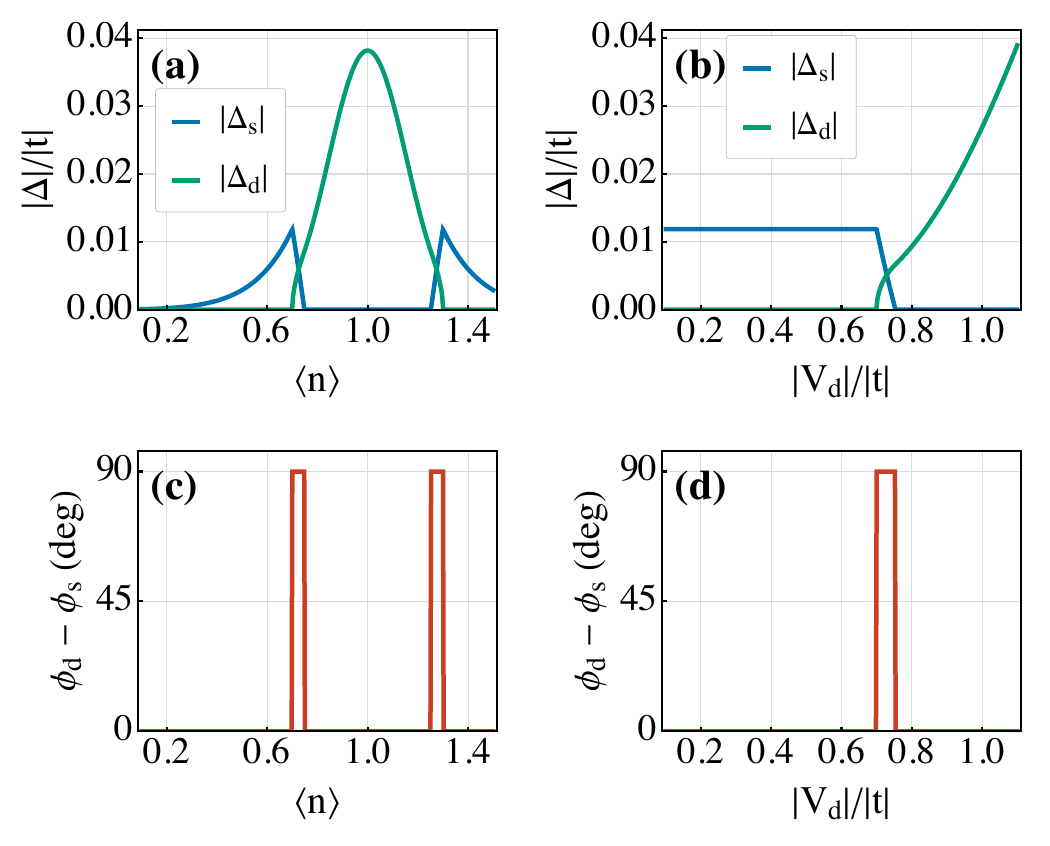}
   \caption{Self-consistent homogeneous solution for competing onsite \(s\)-wave (\(A_{1g}\)) and nearest-neighbor \(d\)-wave (\(B_{1g}\)) pairing on the tetragonal lattice.  Panels (a,c) show the gap amplitudes and relative phase as the density is varied for \(|V_s|/|t|=1\) and \(|V_d|/|t|=0.7\).  Panels (b,d) show the corresponding evolution with \(|V_d|/|t|\) at fixed \(\langle n\rangle=0.7\) and \(|V_s|/|t|=1\).  The narrow region with relative phase \(\pm90^{\circ}\) is the time-reversal-symmetry-breaking \(s\pm id\) state.
   }
   \label{fig_4:tetragonal_phase_diagram}
\end{figure}

For the homogeneous system, the coupled gap and particle density equations are solved self-consistently in momentum
space at $T=0$, with the chemical potential adjusted to maintain the prescribed particle density.
We employ a direct numerical solution of these equations on a $9600\times9600$
momentum mesh, thereby avoiding the critical slowing down associated with iterative self-consistency near
the phase boundaries. The ground state is determined by examining the stability of the competing superconducting solutions and comparing their Helmholtz free energies at fixed particle density. Figure~\ref{fig_4:tetragonal_phase_diagram} shows the homogeneous tetragonal solution.  In panels (a,c), \(|V_s|/|t|=1\) and \(|V_d|/|t|=0.7\) are fixed while the density is varied.  The particle-hole symmetry of the nearest-neighbor model gives a symmetric phase diagram about half filling, \(\langle n\rangle=1\).  A narrow \(s\pm id\) region appears near \(\langle n\rangle\simeq0.7\) and, by symmetry, near \(1.3\).  Panels (b,d) instead fix \(\langle n\rangle=0.7\) and vary \(|V_d|/|t|\).  The two channels coexist in a narrow interval near the crossover between \(s\)- and \(d\)-dominated states, where the relative phase is \(\pm 90^\circ\).
This is also the regime in which a subdominant collective mode is expected to become soft \cite{Balatsky2000,Maiti2015,Kang2018,Clara1,Clara2}.
 
 \begin{figure}
    \includegraphics[width=\columnwidth]{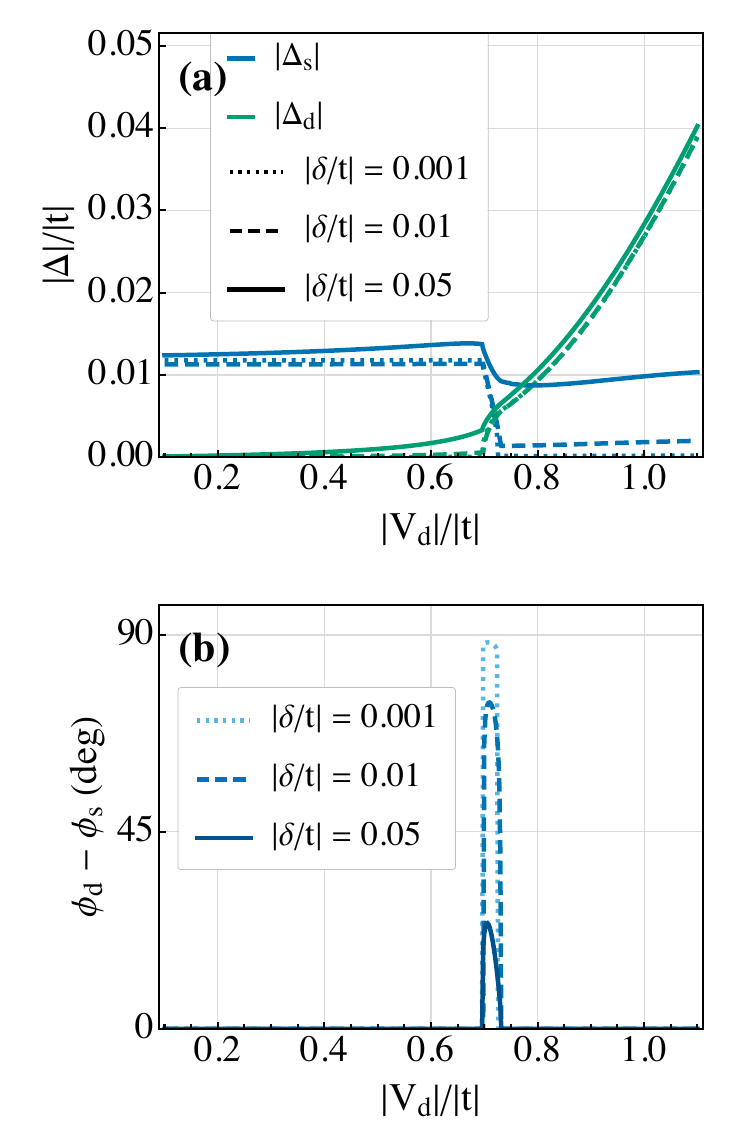}
    \caption{Homogeneous superconducting state for several orthorhombic distortions at \(|V_s|/|t|=1\) and \(\langle n\rangle=0.7\).  (a) Gap amplitudes as a function of \(|V_d|/|t|\).
    Orthorhombicity allows the onsite $s$-wave and $d$-wave components to coexist throughout the superconducting phase diagram, as both transform according to the same irreducible representation of the orthorhombic point group.  (b) Relative phase between the two components.  Increasing orthorhombicity drives the bulk solution away from the tetragonal \(\pm90^{\circ}\) state and toward a real \(s\pm d\) combination.}
    \label{fig_5:s_d_phase_orthorombic}
\end{figure}

Figure~\ref{fig_5:s_d_phase_orthorombic} shows how the homogeneous solution changes once the lattice becomes orthorhombic.  Increasing \(|\delta/t|\) broadens the region in which both gap components are present.  At the same time, the relative phase moves away from the tetragonal \(\pm 90^\circ\) solution and toward the time-reversal-symmetric values \(0^\circ\) or \(180^\circ\).

The numerical results can be understood more clearly using the
Ginzburg--Landau description used by Sigrist \textit{et al.}
for two coupled superconducting components~\cite{sigrist1996influence}.
We use the same rotated coordinates as in Fig.~\ref{fig:1_lattice},
with $x$ perpendicular and $y$ parallel to the twin boundary.  In
this frame the $d_{x_0^2-y_0^2}$ component of the microscopic model
has $d_{xy}$ symmetry.  We write
\[
\eta_s=S e^{i\phi_s}, \qquad
\eta_d=D e^{i\phi_d},
\]
and define the relative phase as
\[
\theta=\phi_d-\phi_s .
\]

The GL free-energy density may be written as
\begin{equation}
f_{\rm GL}=f_{\rm pot}+f_{\rm grad},
\end{equation}
with
\begin{align}
f_{\rm pot}
&=
\alpha_s|\eta_s|^2+\beta_s|\eta_s|^4
+\alpha_d|\eta_d|^2+\beta_d|\eta_d|^4
+\gamma_1|\eta_s|^2|\eta_d|^2
\notag\\
&\quad+
\frac{\gamma_2}{2}
\left(
\eta_s^{*2}\eta_d^2+\eta_s^2\eta_d^{*2}
\right)
+c\epsilon(x)
\left(
\eta_s^*\eta_d+\eta_s\eta_d^*
\right),
\label{eqn:main_gl_potential}
\end{align}
and
\begin{align}
f_{\rm grad}
&=
K_s\left(|P_x\eta_s|^2+|P_y\eta_s|^2\right)
+
K_d\left(|P_x\eta_d|^2+|P_y\eta_d|^2\right)
\notag\\
&\quad+
\frac{K_e}{2}
\left[
(P_x\eta_s)^*(P_y\eta_d)
+
(P_y\eta_s)^*(P_x\eta_d)
+\mathrm{c.c.}
\right],
\label{eqn:main_gl_gradient}
\end{align}
where
$P_j=\partial_j-(2\pi i/\Phi_0)A_j$, with $\mathbf A$ the vector potential and $\Phi_0$
the superconducting flux quantum (Gaussian units).  In the recovery
analysis below we set $\mathbf A=0$, as in the microscopic calculation.
Here $K_s$ and $K_d$ set the energy cost of spatial variations of
the two superconducting components, while $K_e$ couples gradients
of the two components.  The orthorhombic field $\epsilon(x)$ changes
sign across the twin,  breaking the same symmetry as the hopping anisotropy $\delta$ in the
microscopic model.

The first four terms describe the energetic cost of the individual
$s$- and $d$-wave components, $\gamma_1$ and $\gamma_2$ describe
their mutual coupling, and the final term describes the mixing
produced by the orthorhombic environment. 
The $\gamma_2$ term favors a relative phase
$\pm 90^\circ$ when the two components compete, whereas the
orthorhombic term favors a real combination with
$\theta=0^\circ$ or $180^\circ$.  Because $\epsilon(x)$ changes sign across
the twin, the preferred real relative phase is reversed between
the two bulk domains.

For the twin-boundary texture considered here, the order parameters
vary only in the $x$ direction.  The mixed-gradient term discussed
in Appendix~\ref{app_gl} therefore does not contribute to the
recovery normal to the twin.  Far from the boundary, where the
magnitudes have approached their bulk values $S_0$ and $D_0$, 
we define the relative-phase curvature $M_\theta$ through
\begin{equation}
\begin{aligned}
f_{\rm pot}(\theta_0+\delta\theta)
&=f_{\rm pot}(\theta_0)
+\frac{1}{2}M_\theta(\delta\theta)^2
+O((\delta\theta)^4),\\
M_\theta
&=\left.\frac{\partial^2 f_{\rm pot}}
{\partial\theta^2}\right|_{\theta_0}.
\end{aligned}
\end{equation}
For the real bulk states $\theta_0=0^\circ$ or $180^\circ$,
this gives
\begin{equation}
M_\theta=
-4\gamma_2 S_0^2D_0^2\cos(2\theta_0)
-2c\epsilon S_0D_0\cos\theta_0 .
\end{equation}
Here and throughout the manuscript, phase angles are quoted in degrees, 
while angular derivatives in the GL theory are evaluated in radians.
For a homogeneous state, minimization with respect to the relative
phase gives either the real solutions $\theta=0^\circ,180^\circ$ or, for the
complex branch,
\begin{equation}
\cos\theta=
-\frac{c\epsilon}{2\gamma_2S_0D_0}.
\label{eqn:main_phase_minimum}
\end{equation}
Thus in the tetragonal limit, $\epsilon=0$, a positive $\gamma_2$
favors $\theta=\pm 90^\circ$.  Increasing orthorhombicity shifts the
preferred phase away from $\pm 90^\circ$ and eventually toward the real
values $0^\circ$ or $180^\circ$, consistent with the microscopic results in
Fig.~\ref{fig_5:s_d_phase_orthorombic}.

The same GL theory also gives the length over which the relative
phase returns to its bulk value.
Far from the twin, where $S$ and $D$ have reached their bulk
values, the relative-phase recovery length is then
\cite{sigrist1996influence,watashige2015evidence}
\begin{equation}
\xi_\theta^2=\frac{2K_{\rm rel}}{M_\theta}.
\label{eqn:main_phase_length}
\end{equation}
In Ref.~\cite{watashige2015evidence} the onsite $s$-wave component was taken
as real and uniform, which corresponds to the limit $K_s\to\infty$ and
$K_{\rm rel}=K_dD_0^2$.  Here we generalize this result by allowing the phases of
both components to vary, so that the relative phase is controlled by the
reduced stiffness
\begin{equation}
K_{\rm rel}
=
\frac{K_sS_0^2K_dD_0^2}
     {K_sS_0^2+K_dD_0^2}.
\label{eqn:main_Krel}
\end{equation}

Consequently, the relative-phase recovery length $\xi_\theta$ increases as the phase-restoring coefficient $M_\theta=2S_0D_0(|c\epsilon|-2\gamma_2S_0D_0)$ decreases, and diverges at a continuous transition from a real to a complex superconducting state, where $M_\theta$ vanishes. For finite orthorhombicity, the bilinear coupling between the two superconducting components keeps both amplitudes nonzero at this transition, so that the relative-phase stiffness remains finite and positive within the GL description.

The gap magnitudes behave somewhat differently.  Because the
$s$- and $d$-wave amplitudes are coupled, small deviations of the
two magnitudes from their bulk values do not recover independently.
Instead, the linearized GL equations contain two collective amplitude
modes, with a shorter and a longer recovery length,
$\xi_{\rm short}$ and $\xi_{\rm long}$.  Each physical gap component
can contain contributions from both modes, so in general there is no
independent ``$s$-wave coherence length'' or ``$d$-wave coherence
length.''  The expressions for these two amplitude modes and their
recovery lengths are given in Appendix~\ref{app_gl_amplitude}.

This provides the motivation for describing the microscopic
amplitude profiles by short- and long-range contributions.  We stress,
however, that the recovery lengths reported below are extracted directly
from the self-consistent $T=0$ profiles; they are not obtained from the
GL coefficients.

Appendix~\ref{app_gl} provides the weak-coupling expressions for the Ginzburg--Landau coefficients that determine the equilibrium order parameters and their recovery lengths. In particular, the quartic coefficients $\gamma_1$ and $\gamma_2$, which couple the two superconducting components ($\gamma_2$ also sets their preferred relative phase), are given by
\begin{equation}
\gamma_1=4\beta_0
\left\langle f_s^2f_d^2\right\rangle_{\mathrm{FS}},
\qquad
\gamma_2=2\beta_0
\left\langle f_s^2f_d^2\right\rangle_{\mathrm{FS}}>0,
\label{eqn:main_weak_coupling_gamma}
\end{equation}
where we denote the weak-coupling pairing basis functions by $f_m(\mathbf{k})$, normalized such that
$\langle f_m^2\rangle_{\mathrm{FS}}=1$ for $m=s,d$. Their normalization is absorbed into
the definitions of the corresponding GL fields and couplings.

Here $\langle\cdots\rangle_{\rm FS}$ denotes an average over the
Fermi surface and
$\beta_0=7\zeta(3)N_F/(16\pi^2k_B^2T_c^2)$ near $T_c$.  
The positive value of $\gamma_2$ means that, in the absence of
orthorhombic locking, the system lowers its energy by choosing a
relative phase $\theta=\pm90^{\circ}$.  The orthorhombic term competes
with this tendency and favors the real states $\theta=0^\circ$ or $180^\circ$.

\begin{figure*}[t]
    \centering
    \includegraphics[width=0.49\textwidth]{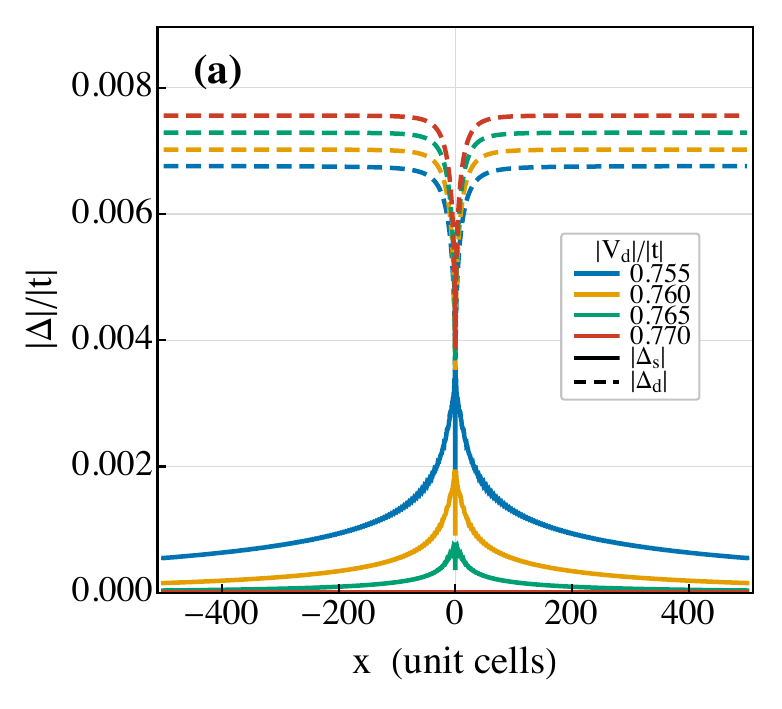}
    \hfill
    \includegraphics[width=0.49\textwidth]{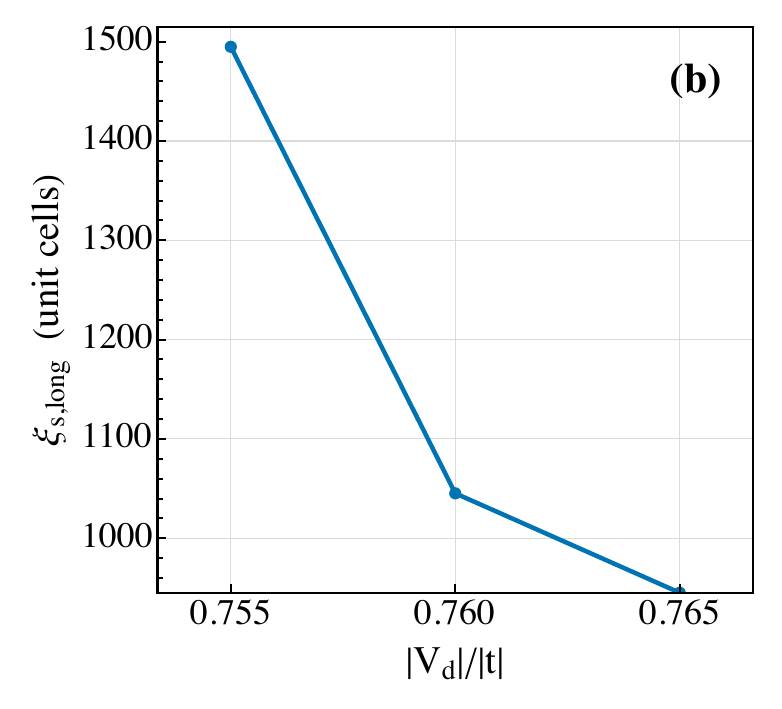}
    \caption{
    Superconducting order near a nonmagnetic impurity line
    parallel to the $[110]$ direction in the tetragonal system ($\delta=0$). Impurity potential $V_{\rm imp}/|t|=1$.
    (a) Spatial profiles of the onsite $s$-wave
    ($|\Delta_s|$, solid lines) and $d$-wave
    ($|\Delta_d|$, dashed lines) gap amplitudes
    for $|V_d|/|t|=0.755$, $0.760$, $0.765$, and $0.770$.
    The impurity line is located at $x=0$, and distances
    are measured in two-sublattice unit cells.
    The $d$-wave amplitudes are evaluated on the
    physical bonds.
    The impurity suppresses the $d$-wave order while
    locally inducing an $s$-wave component, whose
    amplitude increases as $|V_d|$ decreases.
    (b) Long recovery length $\xi_{s,\mathrm{long}}$
    of the induced onsite $s$-wave amplitude as a
    function of $|V_d|/|t|$, obtained from direct
    two-exponential fits to the self-consistent
    spatial profiles. The fits use system size
    $N_c=16000$, with the asymptotic $s$-wave
    amplitude fixed to zero.
    }
    \label{fig:impurity_gap_recovery}
\end{figure*}

\subsection{Line impurities and twin boundaries}

Before turning to a crystallographic twin, it is useful to compare with a simpler extended defect. Point defects and impurity scattering in unconventional superconductors have been studied extensively; for reviews, see
Refs.~\cite{Balatsky,alloul2009defects}.   Here we use a line of impurities mainly as a reference problem.  Because the impurity line is parallel to \([110]\), translation symmetry along the line is preserved and the same Fourier reduction can be used.

\subsubsection{Line of impurities}

Figure~\ref{fig:impurity_gap_recovery}(a) shows the spatial response of the superconducting order to a nonmagnetic impurity line. For each pairing strength, the chemical potential is fixed at the value corresponding to an average electron density of $\langle n\rangle=0.7$ in the homogeneous system. The $d$-wave gap is strongly suppressed near the defect, consistent with pair breaking in a sign-changing superconductor. At the same time, the impurity locally favors a complex $s\pm id$ admixture for $|V_d|/|t|< 0.77$ (Appendix~\ref{app_gl_tetragonal}) within an otherwise $d$-wave superconductor. The impurity-induced $s$-wave amplitude grows rapidly as $|V_d|/|t|$ approaches from above the critical value of approximately $0.752$, at which the $s\pm id$ state emerges in the homogeneous system. Below we focus on pairing strengths close to this critical value, where the subdominant $s$-wave component becomes soft.

A striking feature is the large difference in the spatial extent of the two order parameters. While the dominant suppression of the $d$-wave gap remains concentrated near the impurity line, the induced $s$-wave component extends over much larger distances. Figure~\ref{fig:impurity_gap_recovery}(b) quantifies this behavior through the long recovery length extracted from two-exponential fits to the self-consistent $s$-wave profiles. As $|V_d|/|t|$ decreases from $0.765$ to $0.755$, this length increases from approximately $945$ to $1495$ two-sublattice unit cells. For $|V_d|/|t|=0.751$, the spatial decay becomes so slow that a reliable asymptotic recovery length cannot be extracted within the accessible system size.

This rapid growth is consistent with the progressive softening of the competing $s$-wave pairing channel as the system approaches the region of time-reversal-symmetry-breaking superconductivity.  In the GL description of Appendix~\ref{app_gl_tetragonal}, the tail of the induced component is set by the imaginary $s$-wave mode of the pure $d$-wave state, with recovery length $\xi_{sI}=\sqrt{K_s/m_I}$, which diverges as $m_I\rightarrow0$ at the onset of the $s\pm id$ state.  The impurity calculations (tetragonal, $|V_d|/|t|=0.755$--$0.765$) lie just above this onset.  At the twin, by contrast, the orthorhombic coupling $|c\epsilon|$ keeps the relative-phase curvature finite, and the relative-phase length reduces to $\xi_{sI}$ only for $\epsilon\rightarrow0$ [Eq.~\eqref{eqn:appc_tetragonal_phase_length}].  This is why the impurity lengths exceed the twin-boundary lengths reported below.

\begin{figure}[t]
    \centering
    \includegraphics[width=\columnwidth]{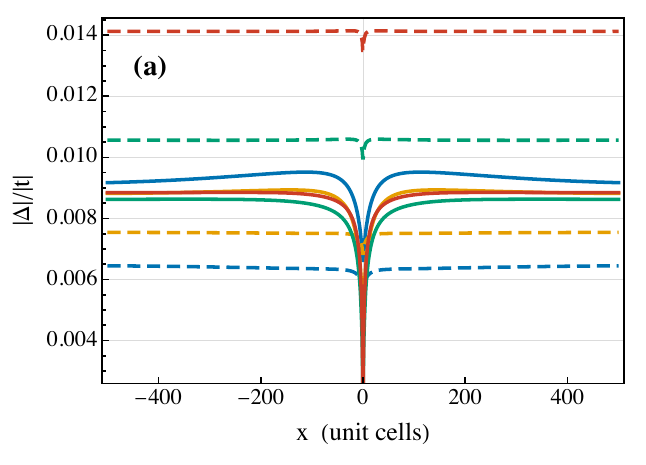}
    \par\vspace{1mm}
    \includegraphics[width=\columnwidth]{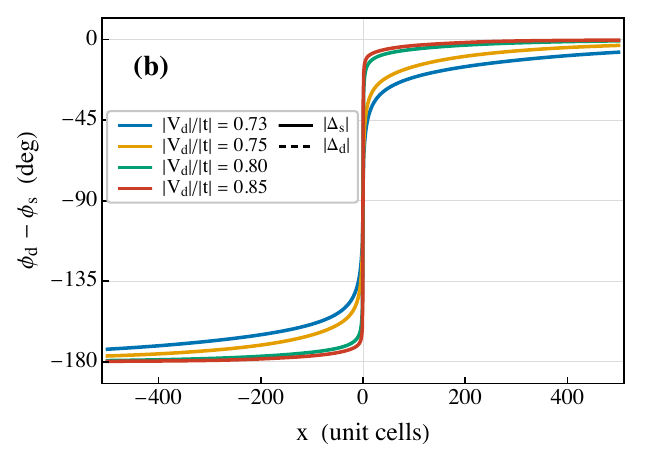}
    \caption{Single-twin order-parameter profiles for
$|V_d|/|t|=0.73$, $0.75$, $0.80$, and $0.85$, with
$|V_s|/|t|=1$, $\langle n\rangle=0.7$, and
$|\delta/t|=0.05$.
(a) Magnitudes of the onsite $s$-wave component
$|\Delta_s|$ (solid) and projected $d$-wave component
$|\Delta_d|$ (dashed).
(b) Relative phase $\phi_d-\phi_s$. The twin is at \(x=0\) and we display here a smaller real space window although the calculation was performed with $N_c=4000$ unit cells.}
    \label{fig:single_twin_profiles}
\end{figure}

\subsubsection{Twin boundary}

We now turn to the crystallographic twin shown in Fig.~\ref{fig:1_lattice}.  Across the boundary the orthorhombic axes are interchanged, so the bulk state on the two sides prefers opposite signs of the \(d\)-wave component relative to the onsite \(s\)-wave component, as observed for the \(s\)-wave component in twinned YBa$_2$Cu$_3$O$_{7-\delta}$ \cite{Kouznetsov1997}.  This is the same symmetry problem considered in the GL analysis of Sigrist \textit{et al.}, where a twin separates two real states with a relative phase differing by \(180^\circ\) and can support a locally complex interpolation \cite{sigrist1996influence}.  Feder \textit{et al.} demonstrated a related effect with a microscopic BdG calculation \cite{feder1997twin}.

The main difference here is that we follow the fully self-consistent low-temperature texture over much longer distances and remove the second twin from the physical problem. This approach can be useful near parameter regions where time-reversal-symmetry-breaking superconductivity forms (near $|V_d|/|t|\sim 0.724$ for $|\delta/t|=0.05$) and the corresponding long recovery lengths can be computationally difficult to model within a BdG approach using a periodic boundary condition.

A periodic supercell necessarily introduces a second twin.  To study one isolated boundary, the calculations in this subsection use the embedded recursive Green-function geometry of Sec.~\ref{sec:model} and Appendix~\ref{app_ERGF}: a long self-consistent region containing the twin is connected to semi-infinite homogeneous domains on the left and right.

Figure~\ref{fig:single_twin_profiles} shows the self-consistent texture around the isolated twin.  Far from the boundary the relative phase approaches \(0^\circ\) on one side and \(180^\circ\) on the other, as expected for the two orthorhombic domains. The relative phase interpolates continuously between the two bulk values of $0^\circ$ and $180^\circ$, and the self-consistent texture becomes locally complex. For the symmetric $(110)$ twin boundary considered here, the equilibrium superconducting texture preserves the combined mirror and time-reversal symmetry, which fixes the relative phase to $\pm90^\circ$ at the twin-boundary center.
The boundary therefore nucleates a local time-reversal-symmetry-breaking region even though the bulk state on either side is real.

\begin{figure}[t]
    \centering
    \includegraphics[width=\columnwidth]{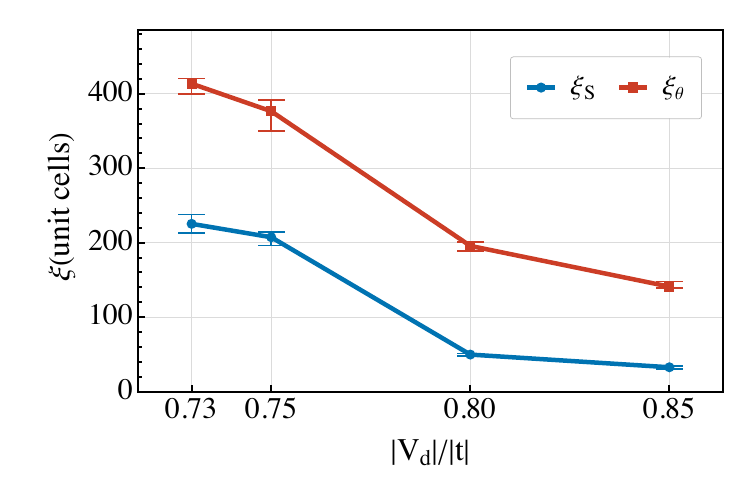}
    \caption{Long recovery lengths extracted from the isolated single-twin calculations.  The spatial recovery is fitted to the two-exponential form in Eq.~\eqref{eqn:main_coherence_fit}.  We define \(\xi_s\) as the long decay length obtained from the onsite amplitude \(|\Delta_s|\), and \(\xi_\theta\) as the long decay length obtained from the relative phase.  The points show the median values obtained over the range of fitting windows for which the extracted lengths remain stable, and the error bars show the corresponding 16th--84th percentile ranges.  A separate \(\xi_d\) is not quoted because a stable long \(d\)-wave mode is not resolved consistently over the full parameter range.}
    \label{fig:coherence_scales}
\end{figure}

The two amplitudes respond differently.  The \(d\)-wave magnitude  is suppressed mainly in a narrow region around the twin, while the onsite \(s\)-wave component is strongly modified at the boundary and can recover over a much longer distance. The narrow region of strong variation close to the twin and the much longer asymptotic recovery therefore represent two different spatial scales.  This distinction becomes important when we compare different values of \(V_d\). As $|V_d|$ is reduced, the recovery of the gap magnitude and of the relative phase becomes increasingly long ranged.  This is especially clear for $|V_d|/|t|=0.73$, where both
the onsite amplitude and the relative phase remain displaced from their bulk values over several hundred cells.  In contrast, the
$d$-wave amplitude response remains concentrated primarily near the twin.  The broad profiles at small $|V_d|$ anticipate the strongly
enhanced recovery lengths quantified below. The contrasting behavior of the onsite $s$-wave component near the impurity line and the twin boundary can be understood within GL theory. Although the quartic coupling describes competition between the two pairing components, their local responses are also influenced by the bilinear coupling and gradient energies. At a twin boundary, the reversal of the orthorhombic field produces a relative-phase rotation, whose gradient energy can be reduced by suppressing both amplitudes. In contrast, near a potential impurity line in the tetragonal system, suppression of the dominant $d$-wave order reduces the energetic penalty for developing the competing $s$-wave component. Thus, competition between the pairing channels does not necessarily imply opposite amplitude responses to different defects.

To quantify the recovery away from the twin, we use the same two-exponential
form for every parameter set,
\begin{equation}
    O_b(r)=B_b
    +A_{b,{\rm short}}e^{-r/\xi_{\rm short}}
    +A_{b,{\rm long}}e^{-r/\xi_{\rm long}},
    \label{eqn:main_coherence_fit}
\end{equation}
where $\xi_{\rm short}<\xi_{\rm long}$, \(O_b(r)\) is the observable on structural branch \(b=L,R\), \(r\) is
the distance from the twin in two-sublattice unit cells, and \(B_b\) is the
fitted asymptotic baseline.  The coefficients \(A_{b,{\rm short}}\) and
\(A_{b,{\rm long}}\) are the branch-dependent weights of the short and long
contributions.  
The two decay lengths are fitted simultaneously to the left and right
sides of the twin, while the asymptotic values and amplitudes are
allowed to differ between the two sides.  We repeat the fit over a
range of fitting windows and quote only lengths that remain stable
when the window is changed. The full fitting procedure and
representative examples are given in Appendix~\ref{app_coherence}.

\begin{figure}[t]
    \centering
    \includegraphics[width=\columnwidth]{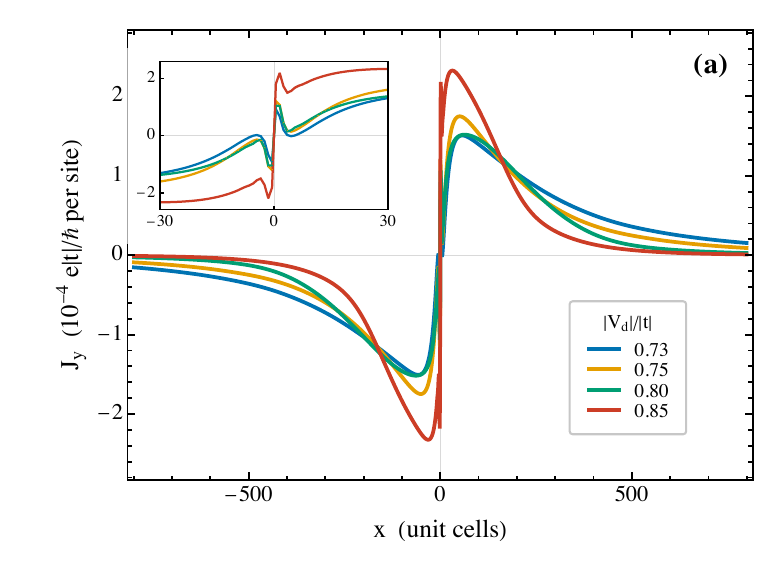}
    \par\vspace{1mm}
    \includegraphics[width=\columnwidth]{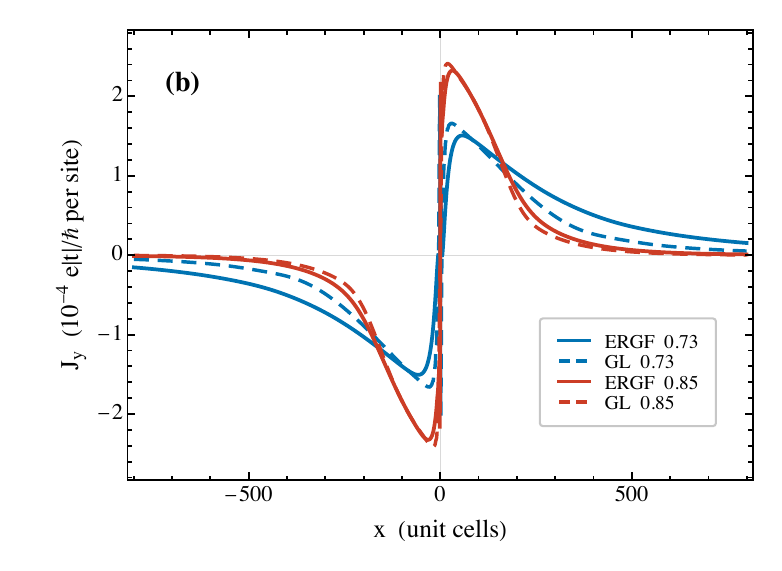}
    \caption{Spontaneous current near an isolated twin boundary.
    (a) Spatial profiles of the current parallel to the twin,
    $J_y(x)$, obtained from the microscopic ERGF calculation for
    $|V_d|/|t|=0.73$, $0.75$, $0.80$, and $0.85$. The inset shows the microscopic current profiles within 30 unit cells on either side of the twin boundary, resolving the nonmonotonic spatial structure in the immediate vicinity of the twin.
    (b) Comparison of the microscopic ERGF current with the
    Ginzburg--Landau current form of Eq.~\eqref{eqn:appc_parallel_current} for representative
    cases $|V_d|/|t|=0.73$ and $0.85$.
    For each value of $V_d$, the GL expression is multiplied by a
    single overall scale factor, so the comparison tests the spatial
    structure of the current rather than its absolute magnitude.
    The twin boundary is located at $x=0$. Meissner screening is neglected in the calculation. }
    \label{fig:twin_current}
\end{figure}

Figure~\ref{fig:coherence_scales} shows only the long component, because this
is the part that controls the asymptotic recovery.  In the notation of the
figure we therefore define
\(\xi_s\equiv\xi_{\rm long}^{(|\Delta_s|)}\) and
\(\xi_\theta\equiv\xi_{\rm long}^{(\theta)}\), with
\(\theta=\phi_d-\phi_s\). For the phase profile, the two sides are fitted relative 
to their respective asymptotic bulk values, which differ by \(180^\circ\) across the twin.  
For $|V_d|/|t|=0.73,\,0.75,\,0.80,\,0.85$, the onsite-amplitude long recovery lengths 
are approximately $225$, $207$, $50$, and $33$ two-sublattice unit cells, respectively, 
while the corresponding relative-phase recovery lengths are 
approximately $414$, $377$, $196$, and $141$ cells. The relative phase therefore remains long ranged over the
whole interval, while the onsite amplitude grows much more sharply on the
lower-\(|V_d|\) side. For $|V_d|/|t|=0.73$ and $0.75$, the fitted ratio $\xi_s/\xi_\theta\simeq0.54$ is close to one half. The GL analysis in Appendix~\ref{app_gl_nonlinear} shows that the leading nonlinear phase--amplitude coupling can generate a contribution with recovery length $\xi_\theta/2$, in addition to the linear amplitude eigenmodes. However, the relative importance of these contributions depends on the GL coefficients and the boundary-induced texture. The observed ratio therefore does not establish a universal relation between the recovery lengths.

\begin{figure*}[t]
    \centering
    \includegraphics[width=\textwidth]{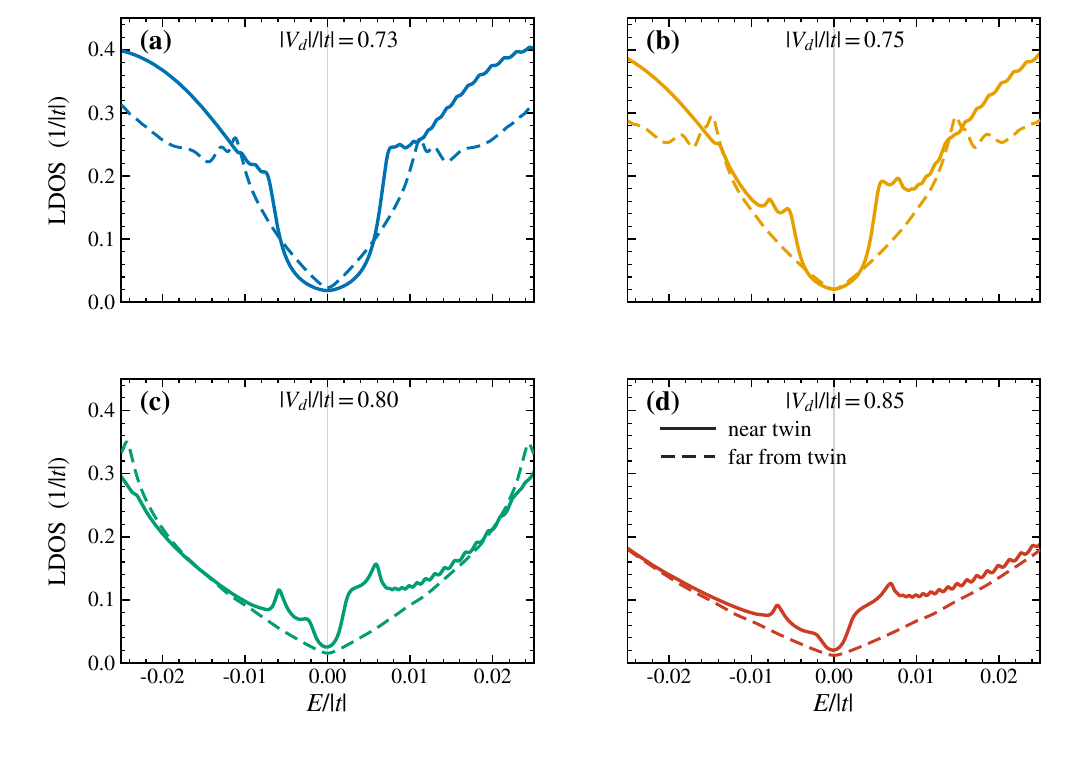}
    \caption{
Local density of states near an isolated twin boundary for
    $|V_d|/|t|=0.73$, $0.75$, $0.80$, and $0.85$.
    In each panel, the solid curve shows the spin-summed LDOS evaluated
    close to the twin ($|x|\simeq 1$), while the dashed curve
    shows the corresponding bulk-like spectrum at
    $|x|\simeq 800$ unit cells.
    All spectra were calculated using
    $N_{k_y}=6400$ and a Lorentzian broadening
    $\eta/|t|=5\times10^{-4}$.
    The twin produces a strong reconstruction of the low-energy spectrum,
    and substantial changes in the spectral weight close to the boundary. 
    }
    \label{fig:single_twin_ldos}
\end{figure*}

The short contribution is not plotted in Fig.~\ref{fig:coherence_scales}, but
it is useful for understanding the shape of the profile close to the twin.
For \(|V_d|/|t|=0.73\) and \(0.75\), the fitted short and long amplitudes in the
onsite channel have opposite signs.  Their superposition produces the broad
nonmonotonic hump visible in the real-space recovery.  For \(0.80\) and
\(0.85\) the two fitted contributions have the same sign and the recovery is
monotonic.  Thus the short component describes more than a correction to the
far tail when the two channels are strongly competing, even though the long
component remains the natural quantity to use as the recovery length.

The $d$-wave amplitude is not shown in
Fig.~\ref{fig:coherence_scales}. Although its core response
is well resolved, the long-distance variation is too small
to extract a reliable recovery length across the parameter
range. The GL analysis suggests that the $d$-wave amplitude
shares the intrinsic recovery modes of the $s$-wave amplitude,
but their contributions to the $d$-wave profile are weak.
We therefore do not quote a separate $\xi_d$.

The results in Fig.~\ref{fig:coherence_scales} are obtained directly from the low-temperature microscopic 
calculations rather than from GL estimates.
These distinct recovery length scales 
combined with the presence of broken time-reversal symmetry near the twin can strongly influence various 
measurable quantities such as the equilibrium current and the local density of states.

The complex order-parameter texture near the twin also generates a
spontaneous equilibrium current parallel to the boundary.  Figure~\ref{fig:twin_current}(a)
shows the microscopic current $J_y(x)$ obtained directly from the ERGF
Green functions for the same single-twin states considered above.
The current is concentrated around the twin but develops a pronounced
long-range tail as the two pairing channels approach stronger competition.
In particular, the current profile becomes substantially broader on reducing
$|V_d|/|t|$ toward the regime where the relative-phase recovery is longest,
even though the peak current does not increase monotonically.  The magnitude
of the local current and the distance over which it extends are therefore
distinct characteristics of the condensate texture.

The current also has a characteristic symmetry about the twin.  The
microscopic profiles are antisymmetric,
$J_y(-x)=-J_y(x)$, corresponding to counterpropagating currents on the two
sides of the boundary.  Consequently the current integrated across the twin
vanishes, even though sizable local equilibrium currents occur close to the
boundary.  The current should therefore be viewed as a spatial signature of
the locally time-reversal-symmetry-breaking condensate rather than as a net
transport current.

\begin{figure*}[t]
    \centering
    \includegraphics[width=\textwidth]{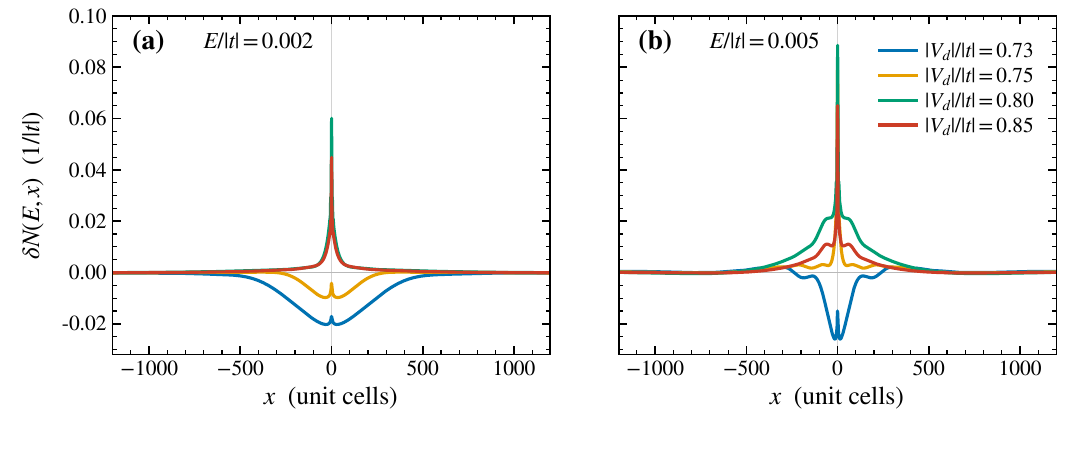}
    \caption{
    Spatial reconstruction of the low-energy local density of states
    across the isolated twin boundary.
    The bulk-subtracted LDOS,
    $N(E,x)-N_{\mathrm{bulk}}(E)$, is shown as a function of unit cell $x$
    for $|V_d|/|t|=0.73$, $0.75$, $0.80$, and $0.85$ at
    (a) $E/|t|=0.002$ and
    (b) $E/|t|=0.005$.
    Here $N(E,x)$ is averaged over the two sites of the reduced unit cell,
    while $N_{\mathrm{bulk}}(E)$ is taken from the corresponding
    homogeneous domain on each side of the twin.
    The twin is located at $x=0$.
    The low-energy spectral modification extends over many unit cells,
    while a sharper local structure is present directly at the boundary.
    All curves were obtained using $N_{k_y}=6400$ and
    $\eta/|t|=5\times10^{-4}$.
    }
    \label{fig:single_twin_spatial_ldos}
\end{figure*}

The origin of this behavior is particularly transparent in the GL
description.  Although the mixed-gradient coefficient $K_e$
does not enter the one-dimensional recovery equations for a texture depending
only on $x$, it generates a current parallel to the twin,
\begin{equation}
 j_y \propto
 K_e\,\mathrm{Im}
 \left[
 \eta_s^* \eta_d'
 -
 (\eta_s')^* \eta_d
 \right],
\end{equation}
as derived in Appendix~\ref{app_gl}.  Figure~\ref{fig:twin_current}(b) compares this
form with the microscopic ERGF current for representative values
$|V_d|/|t|=0.73$ and $0.85$.  A single overall multiplicative factor is used
for each GL curve; no spatial fitting parameters are introduced.  The good
agreement in the shape of the profiles shows that the microscopic current is
generated by the same coupled amplitude--phase texture described by the GL
theory.

We find that the extended tail of $J_y(x)$ is closely connected with the slow relative-phase texture. Fits
restricted to regions far from the twin yield effective current decay lengths approaching $\xi_\theta$. However,
the current contains both amplitude- and phase-gradient contributions, involving several recovery scales and
their combinations. This complicates a two-exponential description and leads to appreciable fitting-window
dependence, preventing a unique current recovery length from being reliably extracted. 

The inset of Fig.~\ref{fig:twin_current}(a) resolves the rapid, nonmonotonic variation of the current in the immediate vicinity of the twin boundary. Interestingly, the spatial extent of this short-range structure is comparable to that over which the $d$-wave amplitude varies appreciably near the twin, as seen in Fig.~\ref{fig:single_twin_profiles}(a). A connection between these features is suggested by the GL current expression in Eq.~\eqref{eqn:appc_parallel_current}, which contains contributions from the spatial gradients of both superconducting amplitudes, in addition to those of their phases. Thus, the rapid amplitude variations near the twin may contribute to the short-range structure of the current, whereas its extended tail is associated with the slowly recovering relative-phase texture. Additional lattice-scale variations of the bond currents can also contribute to the detailed structure in the immediate vicinity of the twin. These short-distance features are particularly pronounced for $|V_d|/|t|=0.85$. In this region, the superconducting order parameters and the bond-resolved currents vary substantially on the lattice scale. In particular, the projected current parallel to the twin vanishes on the inter-cell bond crossing the twin, while the neighboring bonds carry finite currents. Such microscopic variations limit the applicability of the continuum GL description in the immediate vicinity of the twin, although it captures the broader spatial structure of the current profiles.

Since the vector potential is not included in our microscopic calculation, Meissner screening of the spontaneous currents is neglected. Nevertheless, although the counterpropagating currents on either side of the twin give rise to a vanishing net current, their spatial separation generates a local magnetic field perpendicular to the superconducting plane. The extent to which this field is screened depends on the ratio of the characteristic separation between the current distributions to the magnetic penetration depth $\lambda$. Given the extended current profiles obtained here, this separation can be comparable to the penetration depths characteristic of unconventional superconductors. In such a regime, Meissner screening is expected to reduce the induced magnetic field without completely suppressing it. The presence of a local magnetic field near the twin boundary therefore provides a potentially observable signature of the time-reversal-symmetry-breaking superconducting texture.

The condensate texture also leaves a clear signature in the local spectrum.  Figure~\ref{fig:single_twin_ldos} compares the LDOS on the
$a$-sublattice site adjacent to the twin with that on an $a$-sublattice site 800 cells farther into the same domain.  Near the twin it becomes more rounded and develops additional shoulders and resonant peaks at finite energy.  The reconstruction is especially strong for the larger values of \(|V_d|/|t|\).

Near the twin the low-energy spectral weight is strongly suppressed and the spectrum evolves toward a more fully gapped form. The spatially resolved low-energy LDOS shown in
Fig.~\ref{fig:single_twin_spatial_ldos} exhibits a sharp spectral reconstruction at the twin boundary together with a much broader recovery
toward the homogeneous bulk spectrum.  The spatial extent of this reconstruction is strongly energy dependent.  At very low energy,
$E/|t|=0.002$ [Fig.~\ref{fig:single_twin_spatial_ldos}(a)], the broad envelope of the LDOS response follows the same qualitative ordering with
$V_d$ as the long condensate-recovery scales: the response is most extended for the smaller values of $|V_d|/|t|$, where the amplitude and relative-phase
modes are also longest ranged.  At the higher energy $E/|t|=0.005$ [Fig.~\ref{fig:single_twin_spatial_ldos}(b)], the spatial
profile becomes more oscillatory and no longer admits an equally simple interpretation in terms of a single recovery scale.  Thus the LDOS reflects
both the long-range condensate texture and additional energy-dependent quasiparticle structure near the twin. Because the calculated LDOS is evaluated with a finite broadening and the model contains only one electronic band, we do not use the residual low-energy weight to make a quantitative statement about the hard-gap scale measured in FeSe.  The comparison is therefore qualitative.  The main conclusion is that the structural twin generates a complex condensate texture whose amplitude and phase recover over very long and distinct length scales, and that this texture strongly reshapes the low-energy LDOS.

\begin{figure*}[t]
    \centering
    \includegraphics[width=0.90\textwidth]{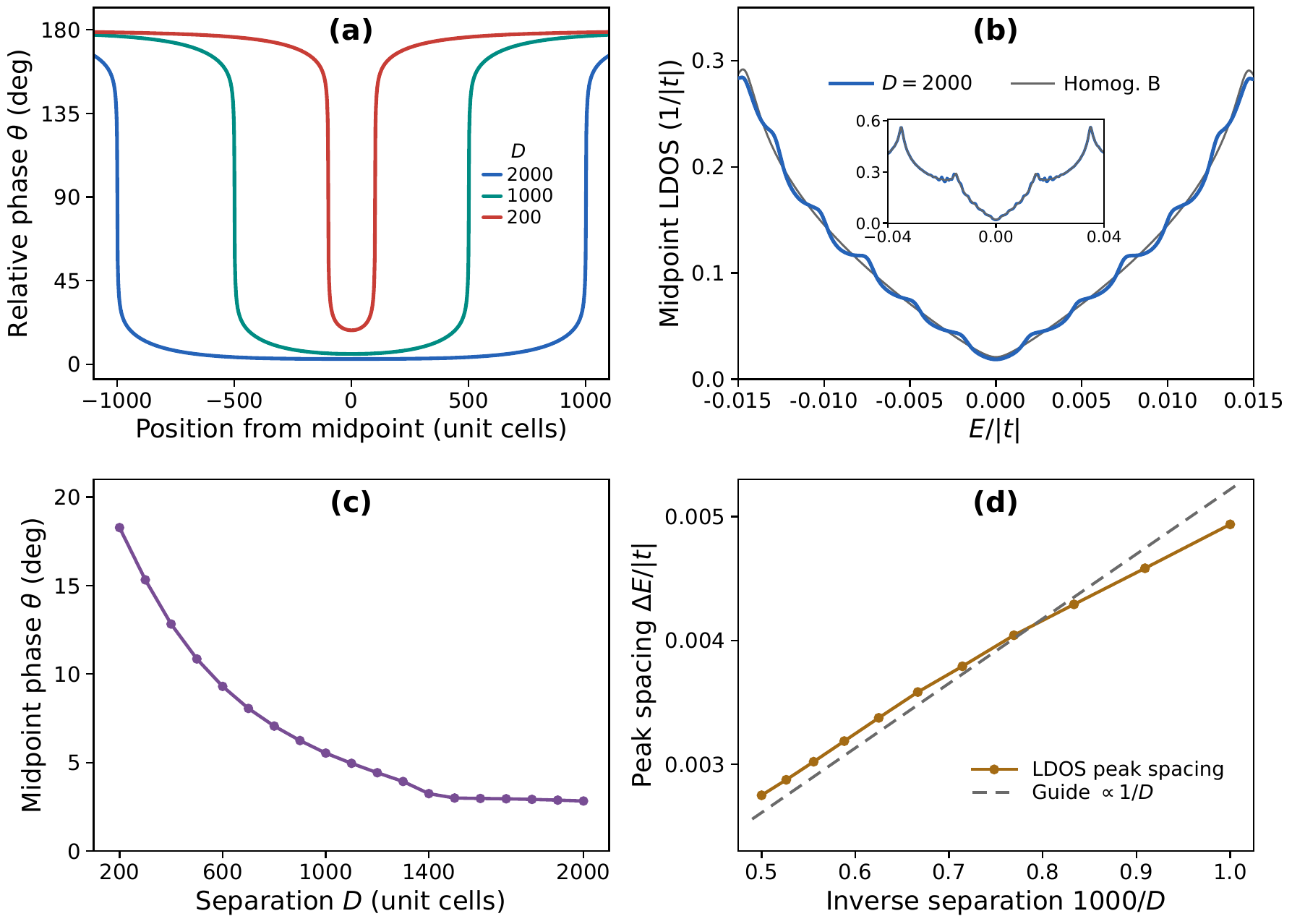}
    \caption{
    Long-range condensate and quasiparticle interference
    between two parallel (110) twin boundaries in an
    A--B--A geometry for $|V_d|/|t|=0.75$.
    (a) Spatial profiles of the relative phase
    $\theta=\phi_d-\phi_s$ for twin separations
    $D=200$, $1000$, and $2000$, measured relative
    to the midpoint of the intervening domain.
    The twin boundaries are located at $x=\pm D/2$.
    (b) Midpoint local density of states (LDOS) for
    $D=2000$, compared with the homogeneous B-domain
    reference. The inset shows the same spectra over
    the extended energy range $|E|/|t|\leq 0.04$.
    (c) Midpoint relative phase as a function of
    twin separation $D$.
    (d) Characteristic energy spacing $\Delta E$
    between successive oscillatory LDOS peaks
    versus inverse separation $1000/D$, for
    $D\geq 1000$, where the oscillations can be
    reliably resolved. The dashed line is a guide
    proportional to $1000/D$.
    The LDOS is spin-summed and averaged over the
    two sublattices, and is calculated using
    $N_{k_y}=6400$ and Lorentzian broadening
    $\eta/|t|=5\times10^{-4}$.
    All spatial distances are expressed in
    two-sublattice unit cells.
    }
    \label{fig:two_twin_interference}
\end{figure*}

\subsection{Long-range interference between twin boundaries}
\label{sec:two_twin}

The long recovery lengths obtained for an isolated twin boundary raise the possibility that the superconducting textures associated with neighboring twins can overlap even when the boundaries are separated by several hundred unit cells. To examine this effect, we consider two parallel (110) twin boundaries in an A--B--A geometry, with a central orthorhombic B domain of width $D$ surrounded by two A domains of the opposite orientation, each of fixed length $L_A=2000$ two-sublattice unit cells. The total length of the self-consistent region is therefore $2L_A+D$, and its two ends are embedded in semi-infinite homogeneous A domains. We perform self-consistent embedded RGF calculations for $|V_d|/|t|=0.75$ and separations ranging from $D=200$ to $D=2000$ two-sublattice unit cells, in steps of 100. We examine both the superconducting order-parameter texture and the resulting local density of states at the midpoint between the twins.

Figure~\ref{fig:two_twin_interference}(a) shows the spatial variation of the relative phase
$\theta=\phi_d-\phi_s$ for three representative separations, $D=200$, $1000$, and $2000$. For widely separated twins,
the relative phase approaches its homogeneous value $\theta=0^\circ$ in the central B domain, while approaching
$\theta=180^\circ$ in the outer A domains. Each boundary supports a spatially extended complex superconducting texture
connecting these two real bulk states. As the separation decreases, the relative-phase textures overlap more strongly,
preventing the central domain from recovering its homogeneous state. For $D=200$, the relative phase remains substantially
displaced from zero throughout the intervening region, whereas for $D=2000$ the deviation is much smaller but
remains finite.

The two-twin calculations also highlight why large system sizes are essential for accurately determining the recovery lengths of an isolated twin boundary. Even at a separation of \(D=1600\) unit cells, the relative phase at the midpoint has not fully recovered its homogeneous value, with deviations of approximately \(4.4^\circ\) and \(2.97^\circ\) for \(|V_d|/|t|=0.73\) and \(0.75\), respectively. At \(D=200\), the corresponding deviations increase to approximately \(26.2^\circ\) and \(18.28^\circ\). To quantify the overlap of the phase textures, we compare the \(D=1600\) midpoint values directly with the isolated-twin results at a distance of 800 unit cells from the boundary, where the phase deviations are \(3.44^\circ\) and \(1.41^\circ\), respectively. A simple superposition of two isolated-twin profiles would therefore predict midpoint deviations of \(6.88^\circ\) and \(2.82^\circ\). This overestimates the self-consistent two-twin result by approximately 36$\%$ for \(|V_d|/|t|=0.73\), while underestimating it by approximately 5$\%$ for \(|V_d|/|t|=0.75\). For \(|V_d|/|t|=0.73\), a comparable discrepancy is found at \(D=1000\), where superposition predicts \(14.08^\circ\), compared with the calculated \(8.84^\circ\). Thus, although the isolated-twin phase tails provide a reasonable estimate of the magnitude of the overlap, their simple superposition does not quantitatively reproduce the two-twin phase texture in general. Consequently, the dependence of the midpoint phase on twin separation cannot be directly used to determine the recovery length of an isolated twin boundary. It is therefore important that the two-twin texture be determined self-consistently. 

The overlapping condensate textures also produce a pronounced reconstruction of the quasiparticle spectrum.
Figure~\ref{fig:two_twin_interference}(b) compares the midpoint LDOS for $D=2000$ with that of the homogeneous
B domain. In addition to the broader superconducting spectral features, the two-twin LDOS exhibits a sequence
of oscillations that is absent from the homogeneous reference. These oscillations are consistent with coherent
quasiparticle propagation and scattering between the two twin boundaries. Their characteristic energy spacing
decreases as the separation increases.

To quantify this behavior, we extract the characteristic spacing $\Delta E$ between successive low-energy
oscillatory maxima. Figure~\ref{fig:two_twin_interference}(d) shows that, for $D\geq1000$, the spacing follows an
approximately inverse-separation dependence, $\Delta E\propto 1/D$. Such a dependence is naturally
expected when the interference condition involves a propagation phase accumulated over the distance
between the two boundaries. Schematically, for a quasiparticle wave number $q(E)$ normal to the twins,
the accumulated phase contains a contribution $2q(E)D$, so that successive interference extrema
are separated in energy by an amount proportional to $1/D$ when the propagation term dominates.
The present system contains multiple transverse-momentum channels and an anisotropic, spatially varying
superconducting gap, so this simple argument should be regarded as a qualitative interpretation rather
than a quantitative description of the individual peaks.

The detailed evolution of these spectral oscillations is presented in Appendix~\ref{app:two_twin_spectra}.
Figure~\ref{fig:two_twin_spectral_evolution}(a) shows representative bulk-subtracted midpoint spectra for
separations from $D=400$ to $D=2000$. At large separations, several relatively regular low-energy
oscillations can be resolved. As the separation is reduced, their characteristic spacing increases and
the oscillatory structure becomes more difficult to distinguish from the broader superconducting spectral
features. Figure~\ref{fig:two_twin_spectral_evolution}(b) follows the first three resolved positive-energy maxima
over the complete range of separations. Their evolution is consistent with the inverse-separation behavior
of the oscillation spacing at large $D$, while the peak assignments become less well defined at smaller
separations.

At the smallest separations, the LDOS also exhibits a pronounced suppression of low-energy spectral
weight and a gap-like minimum. This behavior is consistent with the increasing complex admixture
of the competing superconducting components throughout the intervening domain, which can lift
the nodes of the corresponding real $s\pm d$ state. The finite spectral broadening does not
allow us to establish a hard quasiparticle gap, and quasiparticle interference can contribute to
the detailed spectral structure. We therefore do not interpret every finite-energy maximum as a
separate superconducting coherence peak.

Long-range quasiparticle interference has also been investigated in the context of multiple 
impurities in \(d\)-wave superconductors. Zhu \textit{et al.} demonstrated that quasiparticle 
resonances associated with two potential impurities can hybridize over large separations when the impurities are aligned along a nodal direction, owing to the algebraically decaying quasiparticle wavefunctions along these directions \cite{Zhu2003}. An interesting similarity with the present problem is that the separation between our parallel (110) twin boundaries is also along a diagonal crystallographic direction, potentially allowing low-energy nodal quasiparticles to mediate long-range interference. Indeed, the substantial low-energy spectral weight in the central domain at large twin separations is consistent with the presence of such quasiparticles. Nevertheless, the microscopic origin of the spectral features differs in the two systems. Whereas the impurity problem involves hybridization of quasiparticle resonances associated with individual scatterers, our relatively transparent twin boundaries 
do not exhibit clearly resolved isolated in-gap resonances. 
The observed separation-dependent LDOS oscillations are therefore more naturally associated with coherent quasiparticle propagation and scattering between the boundaries. Thus, although the detailed interference mechanisms differ, nodal quasiparticle propagation may provide a common physical ingredient underlying the long-range spectral response in both systems.

Taken together, these results reveal two complementary manifestations of long-range
interference between twin boundaries. The first is the overlap of superconducting
relative-phase textures, which prevents complete recovery of the homogeneous state
even at very large separations. The second is the separation-dependent
quasiparticle interference structure in the midpoint LDOS. The coexistence of these
effects demonstrates that neighboring twin boundaries can strongly influence
the local superconducting spectrum over distances much larger than the short
length scale associated with the suppression of the dominant pairing amplitude.

\section{Conclusions and Outlook}
\label{sec:conclusions}

We have studied how competing superconducting components respond to extended inhomogeneities, with the main focus on an orthorhombic twin boundary.  The homogeneous calculations provide the reference point.  In tetragonal symmetry the onsite \(s\)-wave and nearest-neighbor \(d\)-wave channels can form a narrow \(s\pm id\) state where the two instabilities are close.  Orthorhombicity changes this balance by allowing the two components to mix directly and by favoring a real \(s\pm d\) bulk state.

A line of impurities can also mix the two channels locally, but a crystallographic twin has an additional effect: it reverses the orthorhombic environment.  The preferred sign of the \(d\)-wave component relative to the onsite \(s\)-wave component therefore changes across the twin.  Our isolated single-twin calculation shows that the order parameter connects the two real bulk states through a complex texture.  The relative phase passes through \(\pm90^{\circ}\) at the boundary, giving a local time-reversal-symmetry-breaking region.

A central result of our microscopic calculations is the emergence of distinct recovery scales in the superconducting condensate near a twin boundary. As the system approaches the instability toward a complex superconducting state, both the onsite-amplitude and relative-phase recovery lengths increase substantially, with the former exhibiting a much stronger sensitivity to the pairing interaction. The interplay between the short- and long-range contributions can also give rise to a nonmonotonic recovery of the onsite amplitude, a feature that cannot be described by a single coherence length. In contrast, the dominant spatial variation of the $d$-wave amplitude remains largely confined to a narrow region near the twin. This hierarchy of recovery scales demonstrates that the spatial extent of the condensate texture is governed not simply by the magnitudes of the superconducting gaps, but by the collective response of the competing pairing components and their proximity to a superconducting instability.

The microscopic weak-coupling derivation of the GL coefficients in Appendix~\ref{app_gl} provides a direct connection between the phenomenological description and the underlying electronic structure and pairing interactions. In particular, it relates the competition between real and complex superconducting states to the microscopic pairing susceptibilities and quartic coupling coefficients, while expressing the gradient stiffnesses in terms of Fermi-surface averages involving the Fermi velocities and pairing form factors. The GL analysis also establishes a connection between the amplitude and relative-phase recovery. Although these fluctuations decouple at linear order around the real homogeneous superconducting state, the relative-phase texture couples nonlinearly to the amplitude fluctuations. In particular, the leading quadratic phase contribution can generate an amplitude response with characteristic length \(\xi_\theta/2\), while higher-order couplings introduce additional scales. These contributions coexist with the intrinsic linear amplitude modes, and their relative importance depends on their amplitudes and decay lengths.

The LDOS follows the same trend: its low-energy reconstruction near the twin extends farthest where the recovery lengths are longest, i.e., closest to the instability toward the complex state.  Far from the twin the spectrum is V-shaped, while near the twin the low-energy spectral weight is strongly suppressed and additional finite-energy structure develops.  We do not regard the present one-band calculation as a quantitative model of FeSe, whose electronic structure and gap anisotropy are multiband and material specific.  Rather, the calculation supports the basic idea that a twin can couple strongly to a soft competing superconducting channel and produce spectral changes over distances much larger than a conventional short core scale. For two parallel twins, the phase textures of neighboring boundaries overlap over several hundred unit cells, and the low-energy spectral weight between them is strongly suppressed, qualitatively similar to the observation between two twin boundaries in FeSe \cite{watashige2015evidence}.

The weak-coupling GL analysis in Appendix~\ref{app_gl} provides a useful way to interpret these results.  In the notation of Sigrist \textit{et al.}, weak coupling gives \(\gamma_2>0\), which favors a complex \(s\pm id\) combination when the two channels are nearly degenerate, while orthorhombicity adds the bilinear \(c\epsilon\) term that selects a real \(s\pm d\) bulk state. The energy cost of changing the relative phase can then become small even while changes in the gap magnitudes remain comparatively costly. This produces a long phase-recovery length without requiring the amplitude recovery to become equally long.  This supports the physical interpretation of the numerical results, but it is not a quantitative fit: GL theory is controlled near \(T_c\), whereas the BdG/ERGF calculations in this paper are at \(T=0\).

In addition, we showed how the LDOS, an observable inaccessible to the GL approach, varies in the presence of a single and two separated twin boundaries.  We verified that the $V$-shaped LDOS far from a twin boundary evolves into a $U$-shaped spectrum near the twin (as seen in Ref. \cite{watashige2015evidence}), together with boundary-induced Andreev bound states.   We have furthermore predicted that the local density of states between orthorhombic twins should display interference effects as a function of the inter-twin boundary distance.  While manipulating the position of one twin relative to another is presumably impractical, one might be able to verify the predictions in statistical wide-field STS studies of samples with a high twin density.

In this sense the present work extends the earlier GL picture of Sigrist \textit{et al.} \cite{sigrist1996influence} and the FeSe analysis of Watashige \textit{et al.} \cite{watashige2015evidence}.  It also complements the earlier microscopic twin-boundary BdG calculation of Feder \textit{et al.} \cite{feder1997twin}.  The key additions are an isolated single-twin geometry, self-consistency over several thousand cells, separate amplitude and phase recovery lengths, and an LDOS calculated from the same converged microscopic state.

The recursive Green-function formulation is important for reaching this conclusion because it allows the single twin to be embedded between semi-infinite homogeneous domains and treated self-consistently over several thousand two-sublattice unit cells.  This removes both physical edges and the artificial second twin of a periodic supercell. Natural extensions of this work include a multiband description of FeSe with realistic gap anisotropy, finite-temperature calculations that connect the low-temperature texture to the Ginzburg--Landau regime near $T_c$, and the inclusion of the vector potential to estimate the screened magnetic fields generated by the spontaneous currents, which could be probed by $\mu$SR or scanning magnetometry. 

\begin{acknowledgments}
A.K. acknowledges support by the Danish National Committee for Research Infrastructure (NUFI) through the ESS-Lighthouse Q-MAT. SM acknowledges the use of ChatGPT (OpenAI) to assist in code development, cross-checking numerical calculations, and refining the presentation and language of the manuscript. SM has reviewed and verified the resulting work and takes full responsibility for its accuracy and content. A.K. acknowledges the use of Claude (Anthropic) to assist in cross-checking calculations and references and in reviewing the manuscript; A.K. has reviewed and verified the resulting contributions.
\end{acknowledgments}

\appendix

\section{Effective one-dimensional model}
\label{app_a}

\subsection{Momentum-space reduction}

In the rotated coordinate system shown in Fig.~\ref{fig:1_lattice}(b),
each unit cell contains two sublattice sites, $a$ and $b$,
with the $b$ site located half a unit cell to the right
and below the $a$ site. We label the unit cells along
the $x$ and $y$ directions by $m$ and $i_y$, respectively.
The four nearest neighbors of a site $(b_m,i_y)$ are
\begin{equation}
\begin{aligned}
\big\{&
(a_m,i_y),\ (a_m,i_y-1),\\
&(a_{m+1},i_y),\ (a_{m+1},i_y-1)
\big\}.
\end{aligned}
\label{eqn:app_a_bond_geometry}
\end{equation}
The first two bonds connect sites within the same
$x$-indexed cell, while the remaining two connect
sites in adjacent cells. We refer to these as intra-cell
and inter-cell bonds, respectively.

Starting from Eq.~\eqref{eq:hamiltonian}, we perform
a Fourier transformation along the $y$ direction
parallel to the twin boundary,
\begin{equation}
c^\alpha_{m,i_y,\sigma}
=\frac{1}{\sqrt{N_{k_y}}}
\sum_{k_y}e^{-ik_y i_y}
c^\alpha_{m,\sigma}(k_y),
\label{eqn:2_ft}
\end{equation}
where $\alpha=a,b$ denotes the sublattice and $N_{k_y}$
is the number of unit cells along the $y$ direction.
The Fourier basis satisfies
\begin{equation}
\frac{1}{N_{k_y}}\sum_{i_y}e^{-i(k_y-k_y')i_y}
=\delta_{k_y,k_y'}.
\label{eqn:3_delta}
\end{equation}

The Fourier transformation maps the two-dimensional lattice onto an effective zigzag chain. We use $i$ and $j$ to label the sites of this chain, with $i=a_m$ and $i=b_m$ denoting the two sublattice sites in the $m$th unit cell. The hopping amplitude and pair potential between physical sites $(i,i_y)$ and $(j,j_y)$ are denoted by $t_{ij}(r)$ and $\Delta_{ij}(r)$, respectively, where $r=j_y-i_y$. The corresponding momentum-dependent factors in Eq.~\eqref{eq:effective_hamiltonian} are
\begin{align}
T_{ij}(k_y)&=-\sum_r t_{ij}(r)e^{-ik_y r},
\\
D_{ij}(k_y)&=\sum_r\Delta_{ij}(r)e^{-ik_y r}.
\label{eqn:link_factors}
\end{align}

Using the nearest-neighbor coordinates in
Eq.~\eqref{eqn:app_a_bond_geometry}, the hopping
factors for the intra-cell and inter-cell links are
\begin{align}
T_{b_m a_m}(k_y)
&=-t_{b_m a_m}(0)
-t_{b_m a_m}(-1)e^{ik_y},
\\
T_{b_m a_{m+1}}(k_y)
&=-t_{b_m a_{m+1}}(0)
-t_{b_m a_{m+1}}(-1)e^{ik_y}.
\end{align}
The hopping amplitudes include the local
orthorhombic distortion.

For $d_{x_0^2-y_0^2}$ pairing, the pair potentials
on bonds along $x_0$ and $y_0$ have opposite signs.
Denoting the complex pair potentials on the
$x_0$ bonds by $\Delta_m^{\rm intra}$ and
$\Delta_m^{\rm inter}$, respectively, we obtain
\begin{align}
D_{b_m a_m}(k_y)
&=\Delta_m^{\rm intra}(1-e^{ik_y}),
\\
D_{b_m a_{m+1}}(k_y)
&=\Delta_m^{\rm inter}(e^{ik_y}-1).
\label{eqn:bond_pairing_factors}
\end{align}
The cell dependence of the hopping and pairing
fields allows us to describe the inhomogeneous
superconducting state near the twin boundary.

The matrix elements for the reverse links follow
from Hermiticity and spin-singlet symmetry,
\begin{equation}
T_{ji}(k_y)=T_{ij}^*(k_y),\qquad
D_{ji}(k_y)=D_{ij}(-k_y).
\label{eqn:link_symmetries}
\end{equation}
Together, these expressions specify all nearest-neighbor
matrix elements of the effective one-dimensional
Hamiltonian in Eq.~\eqref{eq:effective_hamiltonian}.

\subsection{Bogoliubov--de Gennes equation}

For spin-singlet pairing we work in the reduced Nambu basis $(c_{i\uparrow}(k_y),c^\dagger_{i\downarrow}(-k_y))$. The Bogoliubov transformation is
\begin{align}
c_{i\uparrow}(k_y)&=\sum_n u_i^n(k_y)\gamma_n(k_y),\\
c^\dagger_{i\downarrow}(-k_y)&=\sum_n v_i^n(k_y)\gamma_n(k_y),
\end{align}
where $n$ runs over the complete eigensystem of the reduced BdG matrix, including negative eigenvalues, and  $\langle\gamma_n^\dagger\gamma_n\rangle=f(E_n)=[\exp(E_n/k_BT)+1]^{-1}$ is the
Fermi--Dirac distribution function, with $k_B$
the Boltzmann constant and $T$ the temperature. The corresponding BdG equation then reads
\begin{equation}
\begin{aligned}
&\sum_j
\begin{pmatrix}
\xi_{ij}(k_y)&D_{ij}(k_y)+\Delta_{s,i}\delta_{ij}\\
D^*_{ji}(k_y)+\Delta^{*}_{s,i}\delta_{ij}&-\xi^*_{ij}(-k_y)
\end{pmatrix}
\begin{pmatrix}u_j^n(k_y)\\v_j^n(k_y)\end{pmatrix}\\
&\hspace{1.7cm}=E_n(k_y)\begin{pmatrix}u_i^n(k_y)\\v_i^n(k_y)\end{pmatrix},
\end{aligned}
\label{eq_bdg_matrix}
\end{equation}
where
\begin{equation}
\xi_{ij}(k_y)=T_{ij}(k_y)-\mu\delta_{ij}.
\end{equation}
The quantities $T_{ij}(k_y)$ and $D_{ij}(k_y)$
are nonzero only for nearest-neighbor sites, with
$T_{ii}=D_{ii}=0$. The onsite pairing is represented
separately by $\Delta_{s,i}$. Since the physical
hopping amplitudes are real,
$\xi_{ij}^*(-k_y)=\xi_{ij}(k_y)$.

\subsection{Self-consistent order parameters and observables}

The spin-summed density is
\begin{align}
n_i&=\frac{1}{N_{k_y}}\sum_{k_y,n}
\Big[|u_i^n(k_y)|^2 f(E_n)\notag\\
&\hspace{1.1cm}+|v_i^n(k_y)|^2[1-f(E_n)]\Big].
\label{eq_density}
\end{align}

For a physical bond with transverse displacement $r=j_y-i_y$, the symmetric singlet anomalous amplitude is
\begin{align}
F_{ij}(r)&=\frac{1}{2N_{k_y}}\sum_{k_y,n} f(E_n)
\Big[u_i^n(k_y)v_j^{n*}(k_y)e^{ik_y r}\notag\\
&\hspace{1.5cm}+u_j^n(k_y)v_i^{n*}(k_y)e^{-ik_y r}\Big].
\label{eqn:singlet_amplitude}
\end{align}
The self-consistent onsite and projected $d$-wave pair potentials are
\begin{align}
\Delta_{s,i}&=V_s F_{ii}(0),\notag\\
\Delta_m^{\rm intra}&=\frac{V_d}{2}
 \big[F_{a_m b_m}(0)-F_{a_m b_m}(1)\big],\notag\\
\Delta_m^{\rm inter}&=\frac{V_d}{2}
 \big[F_{b_m a_{m+1}}(-1)-F_{b_m a_{m+1}}(0)\big].
\label{eq_gap}
\end{align}
Here $V_s<0$ and $V_d<0$ are the attractive pairing
interactions in the onsite $s$-wave and nearest-neighbor
$d$-wave channels, respectively. The factor $1/2$ in the bond equations projects the two physical bond amplitudes onto the $d$-wave channel. There is no independent extended-$s$ pairing interaction. The energy $E_n=E_n(k_y)$ is understood in all sums. In the homogeneous limit, a common bond field $\Delta_b$ gives a momentum-space gap contribution $2\Delta_b(\cos k_{x_0}-\cos k_{y_0})$.

The local bond current provides a probe of
time-reversal symmetry breaking. Using the same
notation as above, the bond-current operator,
averaged along the translationally invariant
$y$ direction, is
\begin{align}
j_{ij}(r)
&=\frac{ie\,t_{ij}(r)}{\hbar N_{k_y}}
\sum_{k_y,\sigma}
\Big[
c^\dagger_{i\sigma}(k_y)c_{j\sigma}(k_y)
e^{-ik_y r}
-\mathrm{H.c.}
\Big].
\label{eq_current_operator}
\end{align}

In the reduced Nambu convention its expectation value is
\begin{align}
\langle j_{ij}(r)\rangle&=-\frac{2e t_{ij}(r)}{\hbar N_{k_y}}
\sum_{k_y,n}\mathrm{Im}\Big[ u_i^{n*}(k_y)u_j^n(k_y)f(E_n)e^{-ik_y r}\notag\\
&\quad+v_i^n(k_y)v_j^{n*}(k_y)[1-f(E_n)]e^{ik_y r}\Big].
\label{eq_current_general}
\end{align}
The opposite Fourier phases result from the electron and hole momenta $k_y$ and $-k_y$. The displacement $r$ is the difference of transverse cell indices; the physical bond directions are those specified in Eq.~\eqref{eqn:app_a_bond_geometry}. The site currents along the crystallographic
directions are obtained by averaging the incoming
and outgoing bond currents at each site,
\begin{equation}
\begin{aligned}
j_{a_m}^{\hat{x}_0}
&=\frac{j_{a_m b_m}(0)+j_{b_{m-1}a_m}(-1)}{2},\\
j_{a_m}^{\hat{y}_0}
&=\frac{j_{a_m b_m}(1)+j_{b_{m-1}a_m}(0)}{2},\\
j_{b_m}^{\hat{x}_0}
&=\frac{j_{b_m a_{m+1}}(-1)+j_{a_m b_m}(0)}{2},\\
j_{b_m}^{\hat{y}_0}
&=\frac{j_{b_m a_{m+1}}(0)+j_{a_m b_m}(1)}{2}.
\end{aligned}
\label{eq_site_current}
\end{equation}
These currents are then projected onto the rotated
$x$ and $y$ directions, normal and parallel to
the twin boundary, respectively.

\section{Self-consistent recursive Green-function method}
\label{app_ERGF}

Appendix~\ref{app_a} gives the effective
one-dimensional Hamiltonian, the BdG equation,
and the self-consistency equations. Here we describe
how we solve the same problem using recursive
Green functions, retaining the notation introduced
in Appendix~\ref{app_a}.

\subsection{Block form of the BdG matrix}

For the recursive Green-function formulation, we group
the two neighboring chain sites $a_m$ and $b_m$ into
the unit cell $m$ and introduce the Nambu spinor
\begin{equation}
\Psi_m(k_y)=
\begin{pmatrix}
c_{a_m\uparrow}(k_y)\\
c_{b_m\uparrow}(k_y)\\
c^\dagger_{a_m\downarrow}(-k_y)\\
c^\dagger_{b_m\downarrow}(-k_y)
\end{pmatrix}.
\label{eqn:appb_spinor}
\end{equation}

The quadratic form of the matrix in Eq.~\eqref{eq_bdg_matrix}, in the cell-ordered Nambu basis $\boldsymbol{\Psi}=(\Psi_1,\ldots,\Psi_{N_c})^T$, has the block form
\begin{equation}
\begin{aligned}
\boldsymbol{\Psi}^\dagger H_{\mathrm{BdG}}(k_y)\boldsymbol{\Psi}
={}&\sum_m \Psi_m^\dagger \mathcal{A}_m \Psi_m\\
&+\sum_m\left(\Psi_m^\dagger \mathcal{V}_m \Psi_{m+1}
+\mathrm{H.c.}\right).
\end{aligned}
\label{eqn:appb_block_hamiltonian}
\end{equation}
Here $\mathcal{A}_m$ is the $4\times4$ block
containing all terms within cell $m$, and
$\mathcal{V}_m$ contains the coupling between
cells $m$ and $m+1$. Their matrix elements follow
directly from the hopping and pairing fields in
Eq.~\eqref{eq_bdg_matrix}.
In the basis of Eq.~\eqref{eqn:appb_spinor}, write
$T_I=T_{a_m b_m}(k_y)$, $D_I^\pm=D_{a_m b_m}(\pm k_y)$,
$T_E=T_{b_m a_{m+1}}(k_y)$ and $D_E^\pm=D_{b_m a_{m+1}}(\pm k_y)$.
For the real hopping amplitudes in this work the blocks are explicitly
\begin{equation*}
\mathcal A_m=\begin{pmatrix}
-\mu&T_I&\Delta_{s,a_m}&D_I^+\\
T_I^*&-\mu&D_I^-&\Delta_{s,b_m}\\
\Delta_{s,a_m}^*&(D_I^-)^*&\mu&-T_I\\
(D_I^+)^*&\Delta_{s,b_m}^*&-T_I^*&\mu
\end{pmatrix},
\end{equation*}
\begin{equation*}
\mathcal V_m=\begin{pmatrix}
0&0&0&0\\
T_E&0&D_E^+&0\\
0&0&0&0\\
(D_E^-)^*&0&-T_E&0
\end{pmatrix}.
\end{equation*}
The reverse cell block is $\mathcal V_m^\dagger$. These expressions fix the
orientation and phase convention of the recursion.

At complex frequency $z$,
\begin{equation}
G(z,k_y)=\left[z\Id-H_{\mathrm{BdG}}(k_y)\right]^{-1}.
\label{eqn:appb_green_definition}
\end{equation}
Because each cell has four Nambu components, the elementary inversions in the
recursion are $4\times4$ matrix inversions.

\subsection{Open-chain recursion}

For an open chain, define the Green function $g_m^L$ of a cell connected only
to the part of the chain on its left.  Starting at the first cell,
\begin{align}
g_1^L
&=\left[z\Id_4-\mathcal{A}_1\right]^{-1},
\notag\\
g_m^L
&=\left[
 z\Id_4-\mathcal{A}_m
 -\mathcal{V}_{m-1}^{\dagger}g_{m-1}^L\mathcal{V}_{m-1}
 \right]^{-1}.
\label{eqn:appb_left_recursion}
\end{align}
Similarly, the right-connected functions are
\begin{align}
g_{N_c}^R
&=\left[z\Id_4-\mathcal{A}_{N_c}\right]^{-1},
\notag\\
g_m^R
&=\left[
 z\Id_4-\mathcal{A}_m
 -\mathcal{V}_{m}g_{m+1}^R\mathcal{V}_{m}^{\dagger}
 \right]^{-1}.
\label{eqn:appb_right_recursion}
\end{align}
Here $\Id_4$ is the $4\times4$ identity matrix and $N_c$ is the number of
two-sublattice unit cells.  

The recursive relations above follow directly from block-matrix inversion.
For a matrix written in block form,
\begin{equation}
\begin{pmatrix}
A & B\\
C & D
\end{pmatrix}^{-1}_{11}
=
\left(A-BD^{-1}C\right)^{-1},
\label{eqn:appb_schur}
\end{equation}
where the expression in parentheses is the Schur complement of $D$.
Thus, if cell $m$ is coupled to a connected subsystem whose Green function
is $g$, eliminating that subsystem replaces the bare inverse Green function
$z\Id_4-\mathcal{A}_m$ by
\begin{equation}
z\Id_4-\mathcal{A}_m-\mathcal{V}^{\dagger}g\mathcal{V},
\end{equation}
with the order of $\mathcal{V}$ and $\mathcal{V}^{\dagger}$ determined by the
orientation of the coupling.

For an open nearest-neighbor chain, removing cell $m$ disconnects the
remaining system into independent left and right parts.  Their effects on the
local inverse Green function therefore enter additively as left and right
self-energies.  The exact local block of the full open-chain Green function is
then
\begin{equation}
G_{mm}
=
\left[
 z\Id_4-\mathcal{A}_m-\Sigma_m^L-\Sigma_m^R
\right]^{-1},
\label{eqn:appb_local_green}
\end{equation}
with
\begin{equation}
\Sigma_m^L
=
\mathcal{V}_{m-1}^{\dagger}g_{m-1}^L\mathcal{V}_{m-1},
\qquad
\Sigma_m^R
=
\mathcal{V}_{m}g_{m+1}^R\mathcal{V}_{m}^{\dagger}.
\label{eqn:appb_recursive_selfenergies}
\end{equation}

We denote the $(p,q)$ matrix element of the
$4\times4$ Green-function block $G_{mn}$ connecting
cells $m$ and $n$ by $G_{mn,pq}$, where
$p,q=1,\ldots,4$ label the Nambu components in
Eq.~\eqref{eqn:appb_spinor}.
The same sweeps also give the Green functions
connecting neighboring cells,
\begin{align}
G_{m,m+1}&=G_{mm}\mathcal{V}_m g^R_{m+1},\\
G_{m+1,m}&=g^R_{m+1}\mathcal{V}_m^\dagger G_{mm}.
\label{eqn:appb_neighbor_green}
\end{align}
These matrix elements are required for evaluating
the bond anomalous averages.

For the equal-time correlators it is convenient to use the Hermitian combination
\begin{equation}
\widetilde{G}_{mn}(i\omega,k_y)
=
\frac{1}{2}
\left[
G_{mn}(i\omega,k_y)
+
G_{nm}^{\dagger}(i\omega,k_y)
\right].
\label{eqn:appb_hermitian_green1}
\end{equation}
In the Nambu basis of Eq.~\eqref{eqn:appb_spinor}, the spin-summed
site densities are
\begin{align}
n_{a_m}
&=1+\frac{1}{N_{k_y}}\sum_{k_y}\int_0^\infty\frac{d\omega}{\pi}
\,\mathrm{Re}\left[
\widetilde{G}_{mm,11}-\widetilde{G}_{mm,33}
\right],
\notag\\
n_{b_m}
&=1+\frac{1}{N_{k_y}}\sum_{k_y}\int_0^\infty\frac{d\omega}{\pi}
\,\mathrm{Re}\left[
\widetilde{G}_{mm,22}-\widetilde{G}_{mm,44}
\right].
\label{eqn:appb_density_green}
\end{align}

The onsite anomalous amplitudes defined in
Eq.~\eqref{eqn:singlet_amplitude} are obtained from the
anomalous matrix elements of the local
Green function,
\begin{align}
F_{a_m a_m}(0)
&=\frac{1}{N_{k_y}}\sum_{k_y}
\int_0^\infty\frac{d\omega}{\pi}
\widetilde{G}_{mm,13},
\notag\\
F_{b_m b_m}(0)
&=\frac{1}{N_{k_y}}\sum_{k_y}
\int_0^\infty\frac{d\omega}{\pi}
\widetilde{G}_{mm,24}.
\label{eqn:appb_onsite_anomalous}
\end{align}
The corresponding onsite pair potentials are
\begin{equation}
\Delta_{s,a_m}=V_sF_{a_m a_m}(0),
\qquad
\Delta_{s,b_m}=V_sF_{b_m b_m}(0).
\label{eqn:appb_onsite_gap}
\end{equation}

No additional $k_y$-dependent phase factor appears in
Eq.~\eqref{eqn:appb_onsite_anomalous}, because the two electrons of an
onsite pair occupy the same lattice site.  The nearest-neighbor pair
amplitudes instead connect different sublattice sites.  They therefore
involve the $(1,4)$ and $(2,3)$ anomalous matrix elements of the local
or nearest-cell Green-function blocks, together with the Fourier phase
factors associated with the displacement of the bond along the $y$
direction.  Combining these bond amplitudes with the relative signs
appropriate to the $d_{x_0^2-y_0^2}$ channel gives
the intra-cell and inter-cell bond anomalous averages
$\Phi_m^{\mathrm{intra}}$ and $\Phi_m^{\mathrm{inter}}$ 
\begin{align}
\Phi_m^{\mathrm{intra}}
&=
-\frac{1}{4N_{k_y}}
\sum_{k_y}
\int_0^\infty \frac{d\omega}{\pi}
\Big[
\widetilde{G}_{mm,14}
\left(e^{ik_y}-1\right)
\notag\\
&\hspace{2.2cm}
+
\widetilde{G}_{mm,23}
\left(e^{-ik_y}-1\right)
\Big],
\label{eqn:appb_phi_intra}
\\[4pt]
\Phi_m^{\mathrm{inter}}
&=
\frac{1}{4N_{k_y}}
\sum_{k_y}
\int_0^\infty \frac{d\omega}{\pi}
\Big[
\widetilde{G}_{m,m+1;23}
\left(e^{-ik_y}-1\right)
\notag\\
&\hspace{2.2cm}
+
\widetilde{G}_{m+1,m;14}
\left(e^{ik_y}-1\right)
\Big].
\label{eqn:appb_phi_inter}
\end{align}

The factors $e^{\pm ik_y}-1$, together with the overall signs, implement the
bond projection of Eq.~\eqref{eq_gap}.  The corresponding
nearest-neighbor pair potentials are
\begin{align}
\Delta_m^{\mathrm{intra}}
&=
V_d\,\Phi_m^{\mathrm{intra}},
\notag\\
\Delta_m^{\mathrm{inter}}
&=
V_d\,\Phi_m^{\mathrm{inter}}.
\label{eqn:appb_bond_gap_green}
\end{align}
These are the bond components of $\Delta_{ij}(r)$ entering the BdG
Hamiltonian.

Here $V_d$ is the nearest-neighbor pairing interaction and $N_{k_y}$ is the
number of $k_y$ points.  The relative signs and the factors
$e^{\pm ik_y}-1$ follow directly from the
$d_{x_0^2-y_0^2}$ bond convention encoded in $D_{ij}(k_y)$ in
Appendix~\ref{app_a}; thus these expressions are simply the
Green-function representation of the bond self-consistency equation
\eqref{eq_gap}.  For fixed $(z,k_y)$, all of these local and nearest-cell
blocks are obtained with a number of small-matrix operations proportional
to $N_c$. Together, the densities, onsite and bond pair potentials obtained above are
inserted back into the same BdG Hamiltonian and iterated until
self-consistency is reached.

\subsection{Numerical evaluation of the imaginary-frequency integral}

At $T=0$, the equal-time quantities entering the self-consistency equations
are obtained by integrating the Green function over the positive
imaginary-frequency axis.  These expressions therefore contain integrals of
the form
\begin{equation}
I=\int_0^\infty \mathcal{F}(\omega)\,d\omega,
\end{equation}
where $\mathcal{F}(\omega)$ represents the appropriate
matrix element, or combination of matrix elements,
of the Green function.

To evaluate this integral numerically, it is useful first to replace the
infinite interval $0\leq\omega<\infty$ by a finite interval.  We introduce
\begin{equation}
\omega=\omega_0\frac{u}{1-u},
\qquad
0\leq u<1 ,
\label{eqn:appb_omega_map}
\end{equation}
where $\omega_0$ is an energy scale.  Small values of $u$ correspond to low
frequencies, while $u\rightarrow1$ corresponds to
$\omega\rightarrow\infty$.  With this change of variable,
\begin{align}
I
&=
\int_0^1 du\,
\frac{\omega_0}{(1-u)^2}
\times
\mathcal{F} \!\left(\omega_0\frac{u}{1-u}\right).
\label{eqn:appb_omega_integral}
\end{align}
Thus the full frequency range is retained without introducing an explicit
high-frequency cutoff.

The remaining integral over the finite interval $0\leq u\leq1$ is evaluated
using a standard Gauss--Legendre integration rule.  If $u_\ell$ and
$w_\ell$ denote the corresponding integration points and weights, the
frequency integral is approximated by
\begin{align}
I
&\simeq
\sum_{\ell=1}^{N_\omega}
w_\ell
\frac{\omega_0}{(1-u_\ell)^2}
\mathcal{F}(\omega_\ell),
\label{eqn:appb_omega_sum}
\\
\omega_\ell
&=
\omega_0\frac{u_\ell}{1-u_\ell}.
\end{align}
The integration points lie inside the interval, so the endpoint $u=1$,
which corresponds to infinite frequency, is never evaluated directly.

For each $k_y$ and each frequency $\omega_\ell$, we calculate
$G(i\omega_\ell,k_y)$ and extract the local and nearest-cell matrix elements
required for the density and anomalous averages.  Each contribution is
multiplied by the corresponding factor in
Eq.~\eqref{eqn:appb_omega_sum} and accumulated over frequency.  The result is
then summed over the uniform $k_y$ mesh.

In our calculations we use \(N_\omega=36\) integration points and \(\omega_0=|t|\). We have checked the sensitivity of our results to this choice by independently increasing \(N_\omega\) to 72 and reducing \(\omega_0\) to \(0.1|t|\) for \(|V_d|/|t|=0.75\). In both cases, we obtain good agreement with the original calculation, particularly in the long-distance recovery of the relative phase. The maximum difference in the relative-phase profile is less than \(0.4^\circ\), confirming that our choice of integration parameters is adequate for resolving the long-range condensate textures of interest here.

\subsection{Semi-infinite embedding of a single twin}

A periodic orthorhombic system cannot contain a single TB: after the two
crystal axes are exchanged once, periodic closure necessarily introduces a
second exchange.  
To describe an isolated twin, we place a finite self-consistent
region $C$ between two semi-infinite homogeneous leads,
\begin{equation*}
A_{\infty}\;|\;W_L\;|\;C\;|\;W_R\;|\;B_{\infty}.
\end{equation*}
Here $A_{\infty}$ and $B_{\infty}$ denote the two semi-infinite
homogeneous orthorhombic domains on the left and right of the twin,
respectively.  Their bulk order parameters and chemical potential are
taken from the corresponding homogeneous self-consistent solutions.
The finite region $C$ contains the twin and consists of cells
$m=1,\ldots,N_c$.

We denote the terminal cell of the left lead by $m=0$ and that of the
right lead by $m=N_c+1$.  The matrices $W_L$ and $W_R$ are the
$4\times4$ Nambu coupling matrices connecting these terminal lead
cells to the first and last cells of $C$.  Thus the two interface
terms are
\begin{align}
H_{LC}
&=
\Psi_0^\dagger W_L \Psi_1+\mathrm{H.c.},
\notag\\
H_{CR}
&=
\Psi_{N_c}^\dagger W_R\Psi_{N_c+1}+\mathrm{H.c.}
\label{eqn:appb_interface_coupling}
\end{align}
These interface couplings are not additional fitting parameters.  They are
the hopping and pairing matrices of the corresponding boundary bonds in the
microscopic Hamiltonian.  Thus, when the outer part of $C$ has relaxed to
the homogeneous domain, the connection to the lead is simply a continuation
of the same bulk lattice.

\begin{figure*}[t]
    \centering
    \includegraphics[width=0.90\textwidth]{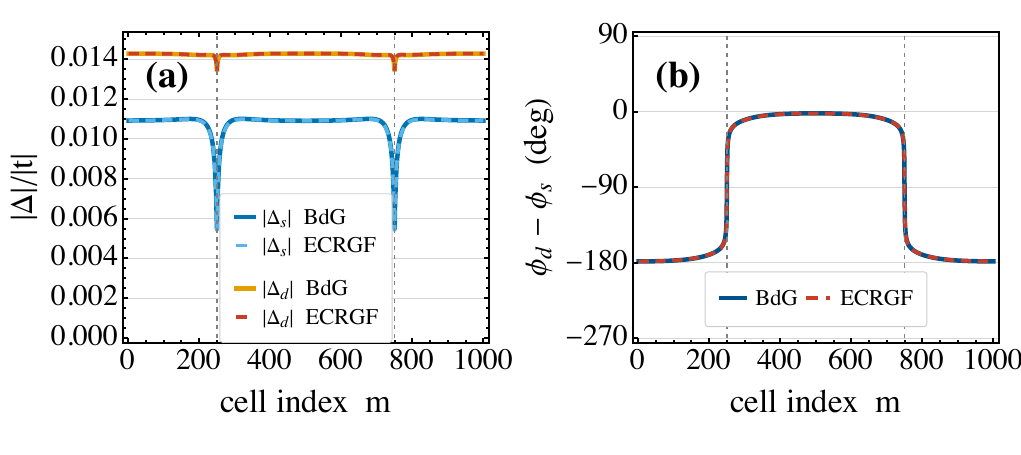}
    \caption{
    Validation of the exact cyclic recursive Green-function (ECRGF) method against direct 
    Bogoliubov--de Gennes (BdG) diagonalization for the same periodic two-twin system with 
    \(N_c=1000\) and \(|V_d|/|t|=0.85\). (a) Magnitudes of the onsite \(s\)-wave component 
    \(|\Delta_s|\) and the projected \(d\)-wave component \(|\Delta_d|\). (b) Relative phase 
    \(\theta=\phi_d-\phi_s\). Solid curves show the direct BdG results, while dashed curves 
    show the ECRGF results. Both calculations use identical Hamiltonian parameters, twin geometry, 
    momentum mesh, and self-consistency conditions. The close overlap confirms that the ECRGF 
    method accurately reproduces the direct BdG solution. At this pairing strength, the relative 
    phase also approaches its homogeneous values of \(0^\circ\) and \(180^\circ\) near the midpoints of the two domains. 
    }
    \label{fig:bdg_ecrgf_validation}
\end{figure*}

The effect of all cells in a semi-infinite lead can be included through the
Green function of its surface cell.  We obtain this quantity using the
iterative surface-Green-function method of L\'opez-Sancho
\textit{et al.}~\cite{LopezSancho1984,LopezSancho1985}.  Consider first the
right lead.  Let $\mathcal{A}_R$ be its homogeneous cell block and
$\mathcal{V}_R$ the coupling from one lead cell to the next.  We start from
\begin{align}
\epsilon_0^s&=\mathcal{A}_R,
&
\epsilon_0&=\mathcal{A}_R,
\notag\\
\alpha_0&=\mathcal{V}_R,
&
\beta_0&=\mathcal{V}_R^\dagger .
\label{eqn:appb_sancho_initial}
\end{align}
Here $\epsilon_n^s$ represents the effective surface-cell block after
iteration $n$, while $\epsilon_n$ represents the corresponding effective
block in the interior of the lead.  The matrices $\alpha_n$ and $\beta_n$
describe the effective coupling to the remaining, more distant part of the
lead.

At each step we first form
\begin{equation}
g_n=
\left[z\Id_4-\epsilon_n\right]^{-1}.
\label{eqn:appb_sancho_g}
\end{equation}
The effective surface and bulk blocks are then updated according to
\begin{align}
\epsilon_{n+1}^s
&=
\epsilon_n^s+\alpha_n g_n\beta_n,
\notag\\
\epsilon_{n+1}
&=
\epsilon_n
+\alpha_n g_n\beta_n
+\beta_n g_n\alpha_n ,
\label{eqn:appb_sancho_eps}
\end{align}
while the couplings to the remaining cells become
\begin{align}
\alpha_{n+1}
&=
\alpha_n g_n\alpha_n,
\notag\\
\beta_{n+1}
&=
\beta_n g_n\beta_n .
\label{eqn:appb_sancho_couplings}
\end{align}
In this way, the effect of increasingly distant lead cells is absorbed into
the effective surface block.  The matrices $\alpha_n$ and $\beta_n$ become
rapidly smaller as this process is repeated.  Once both are below the chosen
tolerance, the remaining cells no longer change the surface Green function
within the required numerical accuracy.  The right-lead surface Green
function is then
\begin{equation}
g_R=
\left[z\Id_4-\epsilon_R^s\right]^{-1}.
\label{eqn:appb_right_surface_green}
\end{equation}

The left lead is treated in exactly the same way.  Because it extends in the
opposite direction, the initial forward and backward couplings are
interchanged,
\begin{equation}
\alpha_0=\mathcal{V}_L^\dagger,
\qquad
\beta_0=\mathcal{V}_L .
\label{eqn:appb_left_sancho_initial}
\end{equation}
This gives the corresponding surface Green function $g_L$.

The surface Green functions $g_L$ and $g_R$ describe the response of the
entire semi-infinite domains as seen from their terminal cells.  They enter
the finite region only through the actual interface couplings $W_L$ and
$W_R$.  The resulting embedding self-energies are
\begin{align}
\Sigma_L
&=
W_L^\dagger g_L W_L,
\notag\\
\Sigma_R
&=
W_R g_R W_R^\dagger .
\label{eqn:appb_lead_selfenergies}
\end{align}
Thus $\mathcal{V}_{L,R}$ determine how propagation continues inside the
semi-infinite leads, whereas $W_{L,R}$ determine how the finite
self-consistent region is connected to those leads.

These self-energies provide the boundary conditions for the recursive Green
function calculation in $C$.  In particular, the first left-connected and
right-connected Green functions are
\begin{align}
g_1^L
&=
\left[
z\Id_4-\mathcal{A}_1-\Sigma_L
\right]^{-1},
\notag\\
g_{N_c}^R
&=
\left[
z\Id_4-\mathcal{A}_{N_c}-\Sigma_R
\right]^{-1}.
\label{eqn:appb_embedded_initial_green}
\end{align}
The recursion then proceeds through $C$ using the cell-to-cell matrices
$\mathcal{V}_m$ exactly as in
Eqs.~\eqref{eqn:appb_left_recursion} and
\eqref{eqn:appb_right_recursion}.
The local Green-function blocks $G_{mm}$ are then
obtained from Eq.~\eqref{eqn:appb_local_green},
with the endpoint self-energies given by
\begin{equation}
\Sigma_1^L=\Sigma_L,\qquad
\Sigma_{N_c}^R=\Sigma_R.
\end{equation}
In this way, a particle propagating out of
$C$ sees an infinite homogeneous domain rather than a finite boundary.

Although $g_L$ and $g_R$ are referred to as surface Green functions, the
final embedded system does not contain a physical free surface at either end
of $C$.  The surface Green function is only an intermediate quantity used to
replace the infinitely many lead cells by the finite self-energies
$\Sigma_L$ and $\Sigma_R$.

The same recursive sweeps also provide the nearest-cell
Green-function blocks $G_{m,m+1}$ and $G_{m+1,m}$
through Eqs.~\eqref{eqn:appb_neighbor_green}.
These full embedded Green functions, rather than the
lead surface Green functions $g_L$ and $g_R$, enter
the self-consistency equations for the onsite and
bond pair potentials.

In our calculations the surface-Green-function iteration is stopped
when the renormalized couplings fall below $10^{-13}$.  Since the lead
Hamiltonians and the chemical potential are fixed during a self-consistency
run, $g_L$ and $g_R$ are calculated once for every required
$(k_y,i\omega)$ point and reused in subsequent iterations.

The lead order parameters are taken from homogeneous bulk solutions
obtained at the same microscopic parameters and kept in a common
global gauge. The outer cells of $C$ are not fixed to these values:
they remain fully self-consistent. For the single-twin calculations,
the region $C$ is chosen sufficiently long that the maximum relative
deviation of the complex order parameters from the corresponding
homogeneous lead values within the first and last eleven unit cells
is less than $0.15\%$.

\subsection{Validation against direct BdG}

The recursive method is first tested on the same periodic two-TB problem that
can also be solved by direct BdG diagonalization.  We use a periodic system with
$N_c=1000$ cells for this comparison, with the same Hamiltonian,
$k_y$ mesh, interaction strengths, orthorhombic distortion, density, and
convergence criteria in both solvers. As shown in Fig.~\ref{fig:bdg_ecrgf_validation}, the recursive and 
direct-BdG results closely overlap for both the gap amplitudes and the relative phase. 
The maximum deviations in the $s$- and $d$-wave
gap amplitudes, normalized by their respective maximum BdG amplitudes, are $0.84\%$ and $0.14\%$,
respectively, while the maximum deviation in the relative phase is $0.56^\circ$.

The benchmark therefore connects the large-system RGF calculations to the conventional BdG-based
method. The same recursive Green-function construction is then used with
semi-infinite embedding to study a single isolated TB at much larger $N_c$.

\section{Weak-coupling Ginzburg--Landau analysis of the twin-boundary modes}
\label{app_gl}

The purpose of this Appendix is to provide a simple long-wavelength
interpretation of the different recovery lengths obtained in the microscopic
calculation.  We use throughout the rotated coordinate system of
Fig.~\ref{fig:1_lattice}, in which $x$ is normal to the twin boundary and
$y$ is parallel to it.  Under this $45^\circ$ rotation the
$d_{x_0^2-y_0^2}$ component of the microscopic model transforms as a
$d_{xy}$ component.  We therefore denote the two GL fields by
$\eta_s$ and $\eta_d$, corresponding respectively to the onsite component
$\Delta_s$ and the projected $d$-wave component $\Delta_d$ used in the
main text.

The GL expansion is controlled close to the superconducting transition
temperature, whereas the BdG and ERGF calculations in the main text are
performed at $T=0$.  We therefore use the GL theory to identify the different 
ways in which the two amplitudes and their relative phase can relax in space 
(the collective modes), and to understand why their length scales differ.

\subsection{GL functional in the twin-boundary coordinate frame}

We write
\begin{equation}
\eta_s=S e^{i\phi_s},
\qquad
\eta_d=D e^{i\phi_d},
\label{eqn:appc_order_parameters}
\end{equation}
where $S$ and $D$ are real and non-negative.  The gauge-covariant
derivative is
\begin{equation}
P_j
=
\partial_j-\frac{2\pi i}{\Phi_0}A_j,
\qquad j=x,y,
\end{equation}
where \(\mathbf A\) is the vector potential and \(\Phi_0\) is the superconducting flux quantum.

In the rotated frame the two-component free-energy density may be written
as \cite{sigrist1991phenomenological,sigrist1996influence,Ren1995,Berlinsky1995,feder1997microscopic}
\begin{align}
&f_{\mathrm{GL}}
={}
f_{\mathrm{pot}}
+
f_{\mathrm{grad}}
+
\frac{|\boldsymbol{\nabla}\times\mathbf A|^2}{8\pi},
\label{eqn:appc_gl}
\\[4pt]
&f_{\mathrm{pot}}
={}
\alpha_s|\eta_s|^2
+\beta_s|\eta_s|^4
+\alpha_d|\eta_d|^2
+\beta_d|\eta_d|^4
\notag\\
&+
\gamma_1|\eta_s|^2|\eta_d|^2
+
\frac{\gamma_2}{2}
\left(
\eta_s^{*2}\eta_d^2
+
\eta_s^2\eta_d^{*2}
\right)
\notag\\
&+
c\epsilon(x)
\left(
\eta_s^*\eta_d
+
\eta_s\eta_d^*
\right),
\label{eqn:appc_potential}
\end{align}
and
\begin{align}
f_{\mathrm{grad}}
={}&
K_s
\left(
|P_x\eta_s|^2+|P_y\eta_s|^2
\right)
+
K_d
\left(
|P_x\eta_d|^2+|P_y\eta_d|^2
\right)
\notag\\
&+
\frac{K_e}{2}
\Big[
(P_x\eta_s)^*(P_y\eta_d)
+
(P_y\eta_s)^*(P_x\eta_d)
+\mathrm{c.c.}
\Big].
\label{eqn:appc_gradient}
\end{align}

Here $\epsilon(x)$ represents the orthorhombic field associated with the
twin.  It has opposite signs in the two domains,
\begin{equation}
\epsilon(-\infty)=-\epsilon_0,
\qquad
\epsilon(+\infty)=+\epsilon_0,
\label{eqn:appc_twin_field}
\end{equation}
up to an overall sign convention.  The microscopic hopping anisotropy
$\delta$ used in the lattice model plays the same symmetry-breaking role.
The detailed form of $\epsilon(x)$ close to the wall is not important for
the asymptotic recovery lengths; for example, one may picture a smooth
interpolation such as
\begin{equation}
\epsilon(x)
=
\epsilon_0
\tanh\!\left(\frac{x}{w_{\mathrm{TB}}}\right),
\end{equation}
where $w_{\mathrm{TB}}$ is the width of the twin region.

The form of Eq.~\eqref{eqn:appc_gradient} is particularly useful for the
present geometry.  For a one-dimensional texture,
\begin{equation}
\partial_y\eta_s
=
\partial_y\eta_d
=
0;
\end{equation}
as in the microscopic calculation, we neglect the vector potential, $\mathbf A=0$,
and the mixed-gradient term vanishes.  The normal recovery of the order
parameter is therefore governed by
\begin{equation}
f_{\mathrm{grad}}^{1D}
=
K_s|\eta_s'|^2
+
K_d|\eta_d'|^2,
\label{eqn:appc_gradient_1d}
\end{equation}
where the prime denotes $d/dx$.  The coefficient $K_e$ can still
be important for a current parallel to the twin, but it does not enter the
one-dimensional recovery lengths derived below.

Equation~\eqref{eqn:appc_gradient} retains the gradient coefficients of
the tetragonal reference system.  Orthorhombicity also permits
corrections of order $\epsilon |\nabla\eta|^2$.  In the rotated
$(x,y)$ frame these include same-component terms proportional to
\[
\epsilon\bigl[
(P_x\eta_m)^*(P_y\eta_m)+\mathrm{c.c.}
\bigr],
\]
as well as an $s$--$d$ mixed-gradient term of the form
\[
\epsilon\bigl[
(P_x\eta_s)^*(P_x\eta_d)
+
(P_y\eta_s)^*(P_y\eta_d)
+\mathrm{c.c.}
\bigr].
\]
For the one-dimensional texture considered here the first type
vanishes because $\partial_y=0$, whereas the second can renormalize
the effective stiffness of the coupled recovery modes.  We neglect
these $O(\epsilon |\nabla\eta|^2)$ corrections in the minimal
long-wavelength treatment below.

\subsection{Weak-coupling coefficients}

The structure of the GL coefficients can be obtained from the same
two-channel weak-coupling model underlying the microscopic calculation.
Write the gap as
\begin{equation}
\Delta(\mathbf{k},\mathbf{R})
=
\eta_s(\mathbf{R})f_s(\mathbf{k})
+
\eta_d(\mathbf{R})f_d(\mathbf{k}),
\label{eqn:appc_gap_basis}
\end{equation}
where $f_s=1$ for the onsite channel and $f_d$ is a real basis
function with $d_{xy}$ symmetry in the rotated frame. Its overall
normalization may be absorbed into $\eta_d$ and the corresponding
interaction strength.  We choose
\begin{equation}
\left\langle f_m^2\right\rangle_{\mathrm{FS}}
=1,
\qquad m=s,d,
\label{eqn:appc_basis_normalization}
\end{equation}
with the Fermi-surface average
\begin{equation}
\langle A\rangle_{\mathrm{FS}}
=
\frac{1}{N N_F}
\sum_{\mathbf{k}}
A(\mathbf{k})
\delta(\xi_{\mathbf{k}}).
\label{eqn:appc_fs_average}
\end{equation}
Here $N_F$ is the normal-state density of states per spin at the Fermi
level.

For separable attractive interactions $g_m=|V_m|$, the quadratic
coefficients are
\begin{align}
\alpha_m
&=
\frac{1}{g_m}-\Pi_{mm},
\\
\Pi_{mm'}
&=
\frac{k_BT}{N}\sum_{\omega_n,\mathbf{k}}
\frac{
f_m(\mathbf{k})f_{m'}(\mathbf{k})
}{
\omega_n^2+\xi_{\mathbf{k}}^2
}.
\label{eqn:appc_pair_susceptibility}
\end{align}
with the fermionic Matsubara frequencies $\omega_n=(2n+1)\pi k_BT$.
In the tetragonal parent system the mixed susceptibility
$\Pi_{sd}$ vanishes by symmetry.  Orthorhombicity removes this
cancellation and generates the bilinear coupling in Eq.~\eqref{eqn:appc_potential}.
Writing the distorted dispersion as
\begin{equation}
\xi_{\mathbf k}(\epsilon)
=
\xi_{\mathbf k}^{(0)}
+\epsilon g_{\mathbf k}
+O(\epsilon^2),
\end{equation}
and expanding $\Pi_{sd}$ to first order in $\epsilon$, the zeroth-order
term vanishes by tetragonal symmetry, while the leading contribution is
linear in $\epsilon$.  The coefficient of the resulting term
$c\epsilon(\eta_s^*\eta_d+\mathrm{c.c.})$ is
\begin{equation}
c =
\frac{2k_BT_c}{N}
\sum_{\omega_n,\mathbf k}
\frac{
\xi_{\mathbf k}^{(0)}
g_{\mathbf k}
f_s(\mathbf k)f_d(\mathbf k)}
{
\left[
\omega_n^2+(\xi_{\mathbf k}^{(0)})^2
\right]^2
},
\label{eqn:appc_c}
\end{equation}
where $\omega_n=(2n+1)\pi k_BT_c$.  As usual in the GL expansion,
the noncritical coefficients are evaluated at the transition
temperature and treated as temperature independent to leading order.

The fourth-order contribution has the compact weak-coupling form
\begin{equation}
f^{(4)}
=
\beta_0
\left\langle
\left|
\eta_s f_s+\eta_df_d
\right|^4
\right\rangle_{\mathrm{FS}},
\label{eqn:appc_quartic_compact}
\end{equation}
where
\begin{equation}
\beta_0
=
\frac{7\zeta(3)N_F}{16\pi^2k_B^2T_c^2}.
\end{equation}
Here $N_F$ denotes the normal-state density of states
at the Fermi level per spin per lattice site. Terms containing odd powers of $f_d$ vanish in the tetragonal
parent system.  Comparison with Eq.~\eqref{eqn:appc_potential} gives
\begin{align}
\beta_s
&=
\beta_0
\langle f_s^4\rangle_{\mathrm{FS}},
\notag\\
\beta_d
&=
\beta_0
\langle f_d^4\rangle_{\mathrm{FS}},
\notag\\
\gamma_1
&=
4\beta_0
\langle f_s^2f_d^2\rangle_{\mathrm{FS}},
\notag\\
\gamma_2
&=
2\beta_0
\langle f_s^2 f_d^2\rangle_{\mathrm{FS}}.
\label{eqn:appc_quartic_coefficients}
\end{align}
Hence, within this simple weak-coupling model,
\begin{equation}
\gamma_1=2\gamma_2,
\qquad
\gamma_2>0.
\label{eqn:appc_gamma_relation}
\end{equation}
The positive $\gamma_2$ is important because, in the absence of
orthorhombic locking, it favors a relative phase of $\pm90^{\circ}$ between
the two components.

The gradient coefficients are obtained from the same expansion.  In the
tetragonal parent system,
\begin{align}
K_m
&=
\beta_0
\left\langle
v_{Fx}^2f_m^2
\right\rangle_{\mathrm{FS}}
=
\beta_0
\left\langle
v_{Fy}^2f_m^2
\right\rangle_{\mathrm{FS}},
\label{eqn:appc_Km}
\end{align}
while the mixed-gradient coefficient in the rotated frame is
\begin{equation}
K_e
=
2\beta_0
\left\langle
v_{Fx}v_{Fy}
f_sf_d
\right\rangle_{\mathrm{FS}}.
\label{eqn:appc_mixed_gradient}
\end{equation}
Here
$\mathbf v_F=\boldsymbol{\nabla}_{\mathbf{k}}\xi_{\mathbf{k}}$.
These expressions show that the spatial recovery lengths depend not only
on the gap amplitudes but also on the Fermi velocity and on how the two
pairing basis functions are distributed around the Fermi surface.

\subsection{Bulk states on the two sides of the twin}

We now examine how the orthorhombic field changes the preferred
relative phase of the two superconducting components.  We define
the relative phase in the same sense as in the numerical results,
\begin{equation}
\theta=\phi_d-\phi_s .
\label{eqn:appc_theta}
\end{equation}
For spatially uniform order parameters,
$\eta_s=S e^{i\phi_s}$ and $\eta_d=D e^{i\phi_d}$, the free-energy
density of Eq.~\eqref{eqn:appc_potential} becomes
\begin{align}
f_{\rm bulk}
={}&
\alpha_s S^2+\beta_s S^4
+\alpha_d D^2+\beta_d D^4
+\gamma_1 S^2D^2
\notag\\
&+
\gamma_2 S^2D^2\cos(2\theta)
+2c\epsilon SD\cos\theta .
\label{eqn:appc_fbulk}
\end{align}
The amplitudes $S$ and $D$ are determined by minimizing the full
free energy.  To understand the phase locking, however, it is useful
first to regard them as fixed and minimize Eq.~\eqref{eqn:appc_fbulk}
with respect to $\theta$.  This gives
\begin{equation}
\frac{\partial f_{\rm bulk}}{\partial\theta}
=
-2SD\sin\theta
\left(
2\gamma_2SD\cos\theta+c\epsilon
\right)
=0 .
\label{eqn:appc_phase_stationary}
\end{equation}

There are therefore two types of stationary solutions.  The first are
the real states
\begin{equation}
\theta=0,\qquad \theta=\pi ,
\end{equation}
while the second is a complex state satisfying
\begin{equation}
\cos\theta
=
-\frac{c\epsilon}{2\gamma_2SD}.
\label{eqn:appc_complex_bulk}
\end{equation}
For $\gamma_2>0$, the tetragonal system $\epsilon=0$ therefore favors
$\theta=\pm90^{\circ}$, corresponding to the time-reversal-symmetry-breaking
$s\pm id$ state.

For finite orthorhombicity the complex solution remains stable as long
as
\begin{equation}
|c\epsilon|<2\gamma_2SD .
\label{eqn:appc_complex_condition}
\end{equation}
Increasing $|\epsilon|$ continuously moves the preferred relative phase
away from $\pm90^{\circ}$ toward a real value.  When
$|c\epsilon|=2\gamma_2SD$, the complex solution merges with one of the
real solutions.  For stronger orthorhombic locking,
\begin{equation}
|c\epsilon|>2\gamma_2SD ,
\end{equation}
the stable bulk state is real, with
\begin{equation}
c\epsilon\cos\theta_0=-|c\epsilon|.
\label{eqn:appc_real_bulk_sign}
\end{equation}
Thus $c\epsilon>0$ selects $\theta_0=\pi$, whereas
$c\epsilon<0$ selects $\theta_0=0$.

Across a twin boundary $\epsilon$ reverses sign.  The preferred real
bulk phases on the two sides therefore differ by $\pi$.  Close to the
twin, where $|\epsilon(x)|$ is reduced, the orthorhombic phase locking
weakens while the positive $\gamma_2$ term continues to favor a complex
relative phase.  The order parameter can consequently interpolate
between the two real bulk states by rotating through a locally complex
configuration rather than forcing either amplitude to vanish.

The free energy above keeps the leading orthorhombic contribution
quadratic in the superconducting fields.  At the next order in both
$\epsilon$ and the order-parameter amplitudes, symmetry also allows
terms of the form
\begin{equation}
f_{\epsilon}^{(4)}
=
\epsilon
\left[
\lambda_s|\eta_s|^2
+\lambda_d|\eta_d|^2
\right]
\left(
\eta_s^*\eta_d+\eta_s\eta_d^*
\right).
\label{eqn:appc_orth_quartic}
\end{equation}
For uniform amplitudes these terms contribute
\begin{equation}
f_{\epsilon}^{(4)}
=
2\epsilon SD
\left(
\lambda_sS^2+\lambda_dD^2
\right)\cos\theta ,
\end{equation}
and therefore renormalize the effective orthorhombic phase-locking
coefficient,
\begin{equation}
c_{\rm eff}
=
c+\lambda_sS^2+\lambda_dD^2 .
\label{eqn:appc_ceff}
\end{equation}
Near $T_c$ these contributions are of higher order in the
superconducting amplitudes than the bilinear term and are therefore
neglected in the minimal GL treatment used below.  Their main effect
would be to shift quantitatively the crossover between the complex and
real bulk states, without changing the mechanism described above.

\subsection{Relative-phase recovery length}

The long-distance relative-phase scale can be obtained by expanding about
one of the homogeneous real domains.  Far from the twin the amplitudes may
be treated as constant, $S=S_0$ and $D=D_0$.  The phase-gradient energy is
then
\begin{equation}
f_{\mathrm{ph,grad}}
=
K_sS_0^2(\phi_s')^2
+
K_dD_0^2(\phi_d')^2 .
\label{eqn:appc_phase_gradient}
\end{equation}

Only the relative phase is physically relevant for the present mode.  For a
given $\theta'=\phi_d'-\phi_s'$, the common phase adjusts so as to minimize
Eq.~\eqref{eqn:appc_phase_gradient}.  This gives
\begin{equation}
f_{\mathrm{ph,grad}}
=
K_{\mathrm{rel}}(\theta')^2,
\end{equation}
with
\begin{equation}
K_{\mathrm{rel}}
=
\frac{
K_sS_0^2 K_dD_0^2
}{
K_sS_0^2+K_dD_0^2
}.
\label{eqn:appc_relative_stiffness}
\end{equation}

The phase-dependent bulk potential is
\begin{equation}
f_\theta
=
\gamma_2S_0^2D_0^2\cos(2\theta)
+
2c\epsilon S_0D_0\cos\theta .
\label{eqn:appc_phase_potential}
\end{equation}
Let $\theta_0=0$ or $\pi$ be the stable bulk value.  The curvature about
this minimum is
\begin{align}
M_\theta
&=
\left.
\frac{\partial^2f_\theta}{\partial\theta^2}
\right|_{\theta_0}
=
-4\gamma_2S_0^2D_0^2
\cos(2\theta_0)
-2c\epsilon S_0D_0
\cos\theta_0 .
\label{eqn:appc_phase_mass}
\end{align}
Stability of the real bulk state requires $M_\theta>0$.

Writing $\theta(x)=\theta_0+\delta\theta(x)$,
the linearized phase equation is
\begin{equation}
2K_{\mathrm{rel}}
\delta\theta''
=
M_\theta\delta\theta .
\label{eqn:appc_phase_equation}
\end{equation}
The relative phase therefore approaches its bulk value as
$\delta\theta\propto e^{-|x|/\xi_\theta}$, with
\begin{equation}
\xi_\theta
=
\sqrt{
\frac{2K_{\mathrm{rel}}}{M_\theta}
}.
\label{eqn:appc_phase_length}
\end{equation}

Since the stable real state minimizes the bilinear term, it satisfies
Eq.~\eqref{eqn:appc_real_bulk_sign}, and Eq.~\eqref{eqn:appc_phase_length} becomes
\begin{equation}
\xi_\theta^2
=
\frac{
K_{\mathrm{rel}}
}{
S_0D_0
\left(
|c\epsilon|-2\gamma_2S_0D_0
\right)
}.
\label{eqn:appc_phase_length_explicit}
\end{equation}
This is the long phase scale identified in the twin-boundary analysis of
Sigrist \textit{et al.}~\cite{sigrist1996influence}.  If the phase of the $s$-wave component is
held fixed ($K_sS_0^2\rightarrow\infty$), then $K_{\mathrm{rel}}\rightarrow K_dD_0^2$ and
Eq.~\eqref{eqn:appc_phase_length_explicit} reduces to the usual phase-only form
$\xi_\theta^2=K_dD_0/[S_0(|c\epsilon|-2\gamma_2S_0D_0)]$
quoted in that analysis and in Eq.~(B8) of Ref.~\cite{watashige2015evidence}.

The important point is that the denominator of
Eq.~\eqref{eqn:appc_phase_length_explicit} is a \emph{relative-phase
restoring force}.  As
$|c\epsilon|-2\gamma_2S_0D_0\rightarrow0^+$,
the real state approaches a continuous instability toward a complex
$s\pm id$ state and $\xi_\theta$ becomes very large.  This collective
length is distinct from an ordinary estimate of the form
$v_F/\Delta$.

\subsection{Coupled amplitude recovery modes}
\label{app_gl_amplitude}

The two gap magnitudes also need not recover with a single length.  In a
real bulk domain let $\sigma=\cos\theta_0=\pm1$
and define
\begin{equation}
\lambda=\gamma_1+\gamma_2,
\qquad
h=c\epsilon\sigma .
\label{eqn:appc_lambda_h}
\end{equation}
The bulk amplitude potential is then
\begin{align}
f_A
={}&
\alpha_sS^2+\beta_sS^4
+
\alpha_dD^2+\beta_dD^4
\notag\\
&+
\lambda S^2D^2
+
2hSD .
\label{eqn:appc_amplitude_potential}
\end{align}

The homogeneous amplitudes $S_0$ and $D_0$ satisfy
\begin{align}
0
&=
\alpha_sS_0
+
2\beta_sS_0^3
+
\lambda S_0D_0^2
+
hD_0,
\notag\\
0
&=
\alpha_dD_0
+
2\beta_dD_0^3
+
\lambda D_0S_0^2
+
hS_0.
\label{eqn:appc_bulk_amplitudes}
\end{align}

Now write $S=S_0+\delta S$ and $D=D_0+\delta D$.
To linear order the amplitude equations become
\begin{align}
-K_s\delta S''
+
M_s\delta S
+
M_{sd}\delta D
&=0,
\notag\\
-K_d\delta D''
+
M_d\delta D
+
M_{sd}\delta S
&=0,
\label{eqn:appc_amplitude_linear}
\end{align}
where
\begin{align}
M_s
&=
\alpha_s
+
6\beta_sS_0^2
+
\lambda D_0^2,
\notag\\
M_d
&=
\alpha_d
+
6\beta_dD_0^2
+
\lambda S_0^2,
\notag\\
M_{sd}
&=
2\lambda S_0D_0+h .
\label{eqn:appc_amplitude_curvatures}
\end{align}

Seeking a decay mode proportional to
\begin{equation}
\begin{pmatrix}
\delta S\\
\delta D
\end{pmatrix}
=
\begin{pmatrix}
u_s\\
u_d
\end{pmatrix}
e^{-|x|/\xi},
\end{equation}
and defining $q=\xi^{-2}$ gives
\begin{equation}
(M_s-K_sq)(M_d-K_dq)-M_{sd}^2=0.
\label{eqn:appc_amplitude_condition}
\end{equation}
The two solutions are
\begin{equation}
q_\pm
=
\frac{
M_sK_d+M_dK_s
\pm\sqrt{\mathcal D}
}{
2K_sK_d},
\label{eqn:appc_qpm}
\end{equation}
where
\begin{equation}
\mathcal D
=
(M_sK_d-M_dK_s)^2
+
4K_sK_dM_{sd}^2 .
\end{equation}
The corresponding recovery lengths are $\xi_\pm=q_\pm^{-1/2}$.

Since $q_-<q_+$, it is useful to identify
\begin{equation}
\xi_{\mathrm{long}}=\xi_-,
\qquad
\xi_{\mathrm{short}}=\xi_+ .
\label{eqn:appc_long_short}
\end{equation}
The long amplitude mode becomes soft when
$M_sM_d-M_{sd}^2\rightarrow0^+$.

The eigenvector associated with each length contains both $s$- and
$d$-wave components.  For a mode with squared inverse recovery length $q$,
\begin{equation}
\frac{u_d}{u_s}
=
-\frac{M_s-K_sq}{M_{sd}} .
\label{eqn:appc_amplitude_eigenvector}
\end{equation}
The two eigenvalues therefore define collective short and long recovery lengths 
common to both amplitude fields. The \(s\)- and \(d\)-wave amplitudes differ only 
in their projections onto these two modes and in the amplitudes with which the 
twin excites them. Consequently, there is in general no independent 
intrinsic ``\(s\)-wave recovery length'' or ``\(d\)-wave recovery length.''

For each solution $q_\pm$, Eq.~\eqref{eqn:appc_amplitude_eigenvector} determines the relative
$s$- and $d$-wave content of the corresponding decay mode.  We
denote the associated two-component eigenvectors by
\begin{equation}
\mathbf{u}_{\rm short}
=
\begin{pmatrix}
u_{s,+}\\
u_{d,+}
\end{pmatrix},
\qquad
\mathbf{u}_{\rm long}
=
\begin{pmatrix}
u_{s,-}\\
u_{d,-}
\end{pmatrix},
\end{equation}
where $\mathbf{u}_{\rm short}$ corresponds to $q_+$ and
$\mathbf{u}_{\rm long}$ to $q_-$.  Their overall normalization is
arbitrary and may be absorbed into the mode amplitudes.
Far enough from the twin, the amplitude texture therefore has the general
form
\begin{align}
\begin{pmatrix}
\delta S\\
\delta D
\end{pmatrix}
={}
C_{\mathrm{short}}
\mathbf u_{\mathrm{short}}
e^{-|x|/\xi_{\mathrm{short}}}
+
C_{\mathrm{long}}
\mathbf u_{\mathrm{long}}
e^{-|x|/\xi_{\mathrm{long}}}.
\label{eqn:appc_two_modes}
\end{align}
The vectors $\mathbf u_{\rm short}$ and
$\mathbf u_{\rm long}$ describe the relative
$s$- and $d$-wave content of the two bulk recovery
modes. Their decay lengths are properties of the
homogeneous bulk state, whereas the coefficients
$C_{\rm short}$ and $C_{\rm long}$ determine how
strongly the twin boundary excites each mode.

This distinction is useful for understanding the microscopic profiles.
If the two contributions to a particular observable have the same sign,
the recovery is monotonic.  If they have opposite signs, their
superposition can produce an overshoot or broad maximum before the slower
mode finally controls the asymptotic decay.  The existence or absence of
such an overshoot therefore depends on how the boundary projects onto the
two bulk recovery modes, rather than on a new independent coherence length.

\subsection{Nonlinear coupling between phase and amplitude modes}
\label{app_gl_nonlinear}

In a time-reversal-symmetric bulk state, $\theta_0=0$ or $\pi$.
Small amplitude fluctuations and the relative-phase fluctuation
decouple at linear order.  The two amplitude recovery lengths
$\xi_{\rm short}$ and $\xi_{\rm long}$ are therefore eigenlengths of
the coupled amplitude sector, whereas $\xi_\theta$ is the eigenlength
of the relative-phase sector.

The decoupling is, however, only a linear-order result.  To see how a
slow phase texture can influence the amplitudes, write
$\theta=\theta_0+\delta\theta$.  Since $\sin\theta_0=0$ for the real
bulk state,
\begin{align}
\cos\theta
&=
\cos\theta_0
\left[
1-\frac{(\delta\theta)^2}{2}+\cdots
\right],
\notag\\
\cos(2\theta)
&=
1-2(\delta\theta)^2+\cdots .
\label{eqn:appc_phase_nonlinear}
\end{align}
There is therefore no correction linear in $\delta\theta$.  The
leading phase-dependent correction to the bulk free energy is
quadratic in the phase fluctuation,
\begin{equation}
\delta f_{\rm amp-phase}
=
-\left[
2\gamma_2 S^2D^2
+
c\epsilon\,SD\cos\theta_0
\right]
(\delta\theta)^2
+\cdots .
\label{eqn:appc_amp_phase_coupling}
\end{equation}

Expanding $S=S_0+\delta S$ and $D=D_0+\delta D$, the term in
Eq.~\eqref{eqn:appc_amp_phase_coupling} generates contributions to
the linearized amplitude equations proportional to
$(\delta\theta)^2$.  Thus a spatially varying relative phase acts as
a nonlinear source for the amplitude fluctuations. An additional contribution of the same order in the phase fluctuation arises from the relative-phase gradient energy \(K_{\mathrm{rel}}(S,D)(\partial_x\delta\theta)^2\), since the reduced phase stiffness \(K_{\mathrm{rel}}\) also depends on the two gap amplitudes. Expanding this stiffness around the homogeneous amplitudes generates terms proportional to \((\partial_S K_{\mathrm{rel}})\delta S(\partial_x\delta\theta)^2\) and \((\partial_D K_{\mathrm{rel}})\delta D(\partial_x\delta\theta)^2\). Upon variation of the free energy, these terms provide an additional quadratic source in the amplitude equations.  Schematically,
\begin{equation}
\mathcal{L}_{\rm amp}
\begin{pmatrix}
\delta S\\
\delta D
\end{pmatrix}
=
\mathbf{J}_{\theta}\,(\delta\theta)^2+ \mathbf{J}_{\theta}^{\rm grad}\,(\partial_x\delta\theta)^2,
\label{eqn:appc_amp_forced}
\end{equation}
where $\mathcal{L}_{\rm amp}$ is the same linear operator whose
homogeneous solutions define $\xi_{\rm short}$ and $\xi_{\rm long}$.

If the phase recovers asymptotically as
\begin{equation}
\delta\theta\propto e^{-|x|/\xi_\theta},
\end{equation}
the nonlinear source behaves as
\begin{equation}
(\delta\theta)^2
\propto e^{-2|x|/\xi_\theta}.
\end{equation}
Both the potential and gradient contributions therefore generate a nonlinear amplitude response with characteristic recovery length \(\xi_\theta/2\). Higher-order nonlinear terms can introduce additional, shorter recovery scales, such as \(\xi_\theta/4\) and \(\xi_\theta/6\). The full amplitude texture may consequently contain both the intrinsic linear amplitude modes and several nonlinear contributions driven by the relative-phase texture. These latter contributions are forced responses rather than additional independent amplitude eigenmodes. Although \(\xi_\theta/2\) is the longest scale generated by the purely phase-driven nonlinear response, it need not dominate over the intrinsic linear amplitude modes. The relative importance of these contributions depends on their coefficients and decay lengths.

\begin{figure*}[t]
    \centering
    \includegraphics[width=\textwidth]{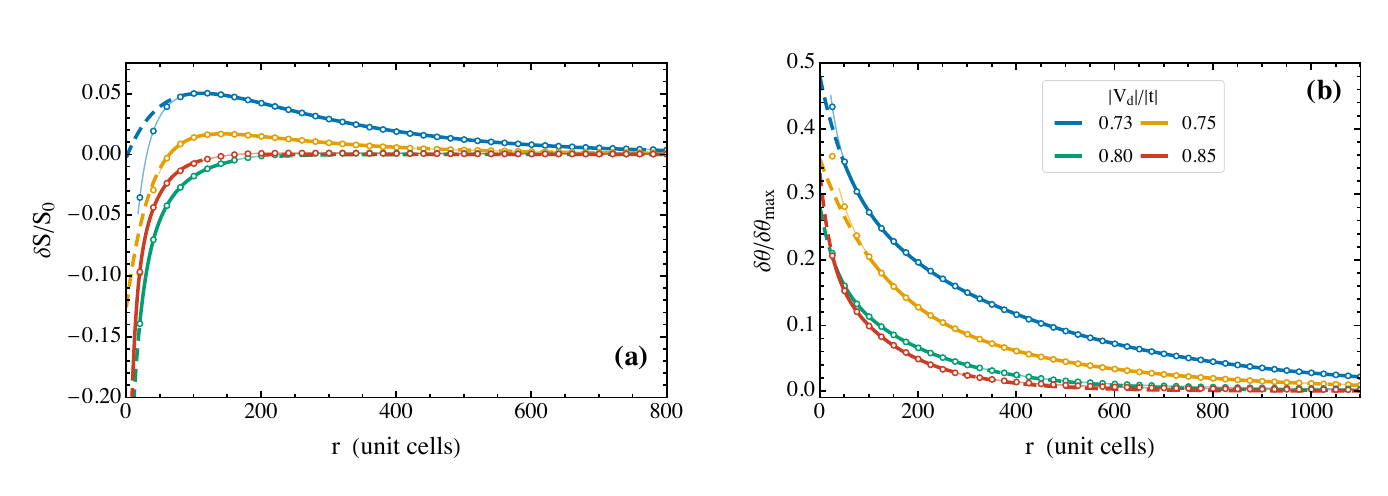}
    \caption{
    Spatial recovery of the superconducting order parameters near an isolated twin boundary. (a) Normalized deviation of the onsite \(s\)-wave amplitude, \(\delta S(r)/S_0\), where \(\delta S(r)=S(r)-S_0\). (b) Normalized relative-phase deviation, \(\delta\theta(r)/\delta\theta_{\max}\), where \(\delta\theta(r)=\theta(r)-\theta_0\) and \(\delta\theta_{\max}=\max_r|\delta\theta(r)|\), evaluated separately for each coupling strength. Symbols represent the self-consistent ERGF results, while solid curves show the selected two-exponential fits. Dashed curves indicate extrapolations outside the fitting windows. The amplitude recovery lengths at \(|V_d|/|t|=0.80\) and \(0.85\) characterize the accessible intermediate-distance regime, where the asymptotic amplitude modes cannot be reliably isolated. The vertical ranges are restricted to emphasize the spatial recovery.
    }
    \label{fig:coherence_fit_diagnostics}
\end{figure*}

\subsection{Mixed gradients and the parallel current}

Although the mixed-gradient coefficient $K_e$ does not enter the
one-dimensional recovery lengths at $\mathbf A=0$, it couples the
twin-boundary texture to a current parallel to the wall.  For a texture
depending only on $x$, expansion of Eq.~\eqref{eqn:appc_gradient} to first
order in $A_y$ gives a contribution proportional to
\begin{equation}
j_y
\propto
K_e\,
\mathrm{Im}
\left[
\eta_s^*\eta_d'
-
(\eta_s')^*\eta_d
\right].
\label{eqn:appc_parallel_current}
\end{equation}
A locally complex $s\pm id$ state can therefore generate a spontaneous
current along a $(110)$ twin, as discussed by Sigrist
\textit{et al.}~\cite{sigrist1996influence}.  Spontaneous currents near defects and domain walls of
$s\pm id$ and $s+is$ states were analyzed in Refs.~\cite{Lee2009,Maiti2015sis,Garaud2014}.  This current is a consequence
of the same relative-phase modulation, but its amplitude and spatial profile
need not define the same length as either of the gap magnitudes. Although the current expression shows a decay over multiple length scales associated with the amplitude and relative-phase recovery, the long-distance current decays as $e^{-|x|/\xi_\theta}$.

\subsection{Tetragonal limit and the impurity-line response}
\label{app_gl_tetragonal}

The collective modes discussed above can also help us understand the long-range response near an impurity line. To make this connection, consider the tetragonal limit, \(\epsilon\rightarrow 0\), on the predominantly \(d\)-wave side of the phase diagram. In this limit, the homogeneous \(s\)-wave amplitude \(S_0\) approaches zero while the \(d\)-wave amplitude \(D_0\) remains finite.

We can examine the fluctuations of the subdominant \(s\)-wave component directly using the GL free energy in Eq.~\eqref{eqn:appc_potential}. Choosing a gauge in which the \(d\)-wave order parameter is real, \(\eta_d=D_0\), we write

\[
\eta_s=s_R+i s_I.
\]

Here \(s_R\) and \(s_I\) represent the real and imaginary \(s\)-wave fluctuations about the pure \(d\)-wave state. Expanding the GL free energy to quadratic order in these fluctuations gives

\[
f_s \simeq
m_R s_R^2+m_I s_I^2
+2c\epsilon D_0s_R
+K_s\left[(\partial_xs_R)^2+(\partial_xs_I)^2\right],
\]

apart from terms independent of \(s_R,s_I\), where

\begin{equation}
m_R=\alpha_s+(\gamma_1+\gamma_2)D_0^2,
\qquad
m_I=\alpha_s+(\gamma_1-\gamma_2)D_0^2.
\label{eqn:appc_tetragonal_masses}
\end{equation}

These coefficients describe the energy cost of developing the real and imaginary \(s\)-wave components, respectively. The distinction is important because an imaginary \(s\)-wave component produces a time-reversal-symmetry-breaking \(s\pm id\) state. As \(m_I\) approaches zero from the positive side, this fluctuation becomes soft and its recovery length, \(\xi_{sI}=\sqrt{K_s/m_I}\), becomes large.

For a small but finite orthorhombic distortion, the bilinear coupling induces a real \(s\)-wave component, with \(S_0\simeq |c\epsilon|D_0/m_R\). The relative phase between the two superconducting components is then well defined. A small change in this phase corresponds to developing an imaginary \(s\)-wave component, with \(|\delta s_I|\simeq S_0|\delta\theta|\).

Using the relative-phase stiffness and curvature derived earlier in Eqs.~\eqref{eqn:appc_relative_stiffness} and~\eqref{eqn:appc_phase_mass}, we obtain, in the limit \(S_0\rightarrow0\),

\[
K_{\mathrm{rel}}\simeq K_sS_0^2,
\qquad
M_\theta\simeq 2m_I S_0^2.
\]

Consequently, the relative-phase recovery length in Eq.~\eqref{eqn:appc_phase_length} approaches

\begin{equation}
\lim_{\epsilon\rightarrow0}\xi_\theta^2
=\lim_{\epsilon\rightarrow0}\frac{2K_{\mathrm{rel}}}{M_\theta}
=\frac{K_s}{m_I}
\equiv\xi_{sI}^2.
\label{eqn:appc_tetragonal_phase_length}
\end{equation}

Thus, although the relative phase itself is undefined when the \(s\)-wave component vanishes, the underlying collective mode remains well defined. It becomes precisely the imaginary \(s\)-wave fluctuation of the pure \(d\)-wave state. In the same limit, the two amplitude modes discussed in Sec.~\ref{app_gl_amplitude} decouple into real \(s\)-wave and \(d\)-wave amplitude fluctuations, with recovery lengths \(\xi_{sR}^2=K_s/m_R\) and \(\xi_d^2=K_d/(4\beta_dD_0^2)\).

This connection also helps explain the contrasting behavior of the superconducting amplitudes near an impurity line and a twin boundary. In the tetragonal limit, a local suppression of the dominant $d$-wave amplitude $D(x)$ reduces the effective quadratic coefficient $m_I(x)=\alpha_s+(\gamma_1-\gamma_2)D^2(x)$ of the imaginary $s$-wave component, potentially favoring its development near the impurity. The resulting profile is determined by the nonlinear GL equations near the defect, while sufficiently far away it decays exponentially into the pure $d$-wave bulk with the recovery length $\xi_{sI}=\sqrt{K_s/m_I}$. In contrast, at a twin boundary the spatial rotation of the relative phase introduces an additional gradient-energy cost that can favor suppression of both superconducting amplitudes. Using the mixed-gradient current expression in Eq.~\eqref{eqn:appc_parallel_current}, and taking the \(d\)-wave amplitude to be constant far from the impurity, we obtain $j_y\propto D_0\,\partial_xs_I$. We therefore predict that, when the imaginary \(s\)-wave mode is excited near an impurity line, the asymptotic current decays over the same length, \(\xi_J=\xi_{sI}\); this current was not computed in the present microscopic impurity calculations.

The important conclusion is that the long-range phase response near a twin boundary and the predicted long-range current response near an impurity line can have the same physical origin: a soft imaginary \(s\)-wave fluctuation associated with proximity to a time-reversal-symmetry-breaking superconducting state. The actual impurity-line response will also depend on scattering and local suppression of superconductivity, which are not captured by this homogeneous GL analysis.

\begin{figure*}[t]
    \centering
    \includegraphics[width=0.90\textwidth]{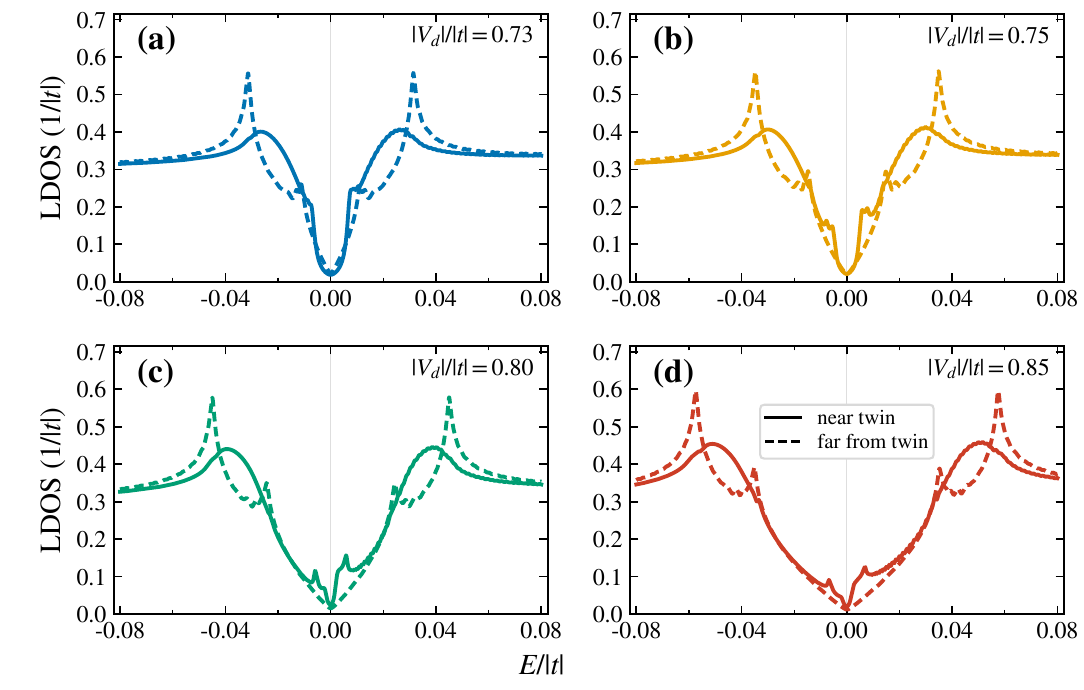}
    \caption{
    Local density of states near an isolated twin boundary
    over an extended energy window for
    $|V_d|/|t|=0.73$, $0.75$, $0.80$, and $0.85$.
    Solid curves show the spin-summed LDOS on the
    $a$-sublattice immediately adjacent to the twin boundary,
    while dashed curves show the corresponding bulk-like
    spectra approximately 800 unit cells away.
    The extended energy window reveals the superconducting
    coherence features of the homogeneous domains and
    provides a broader spectral context for the low-energy
    reconstruction shown in Fig.~\ref{fig:single_twin_ldos}.
    The calculations use $N_{k_y}=6400$ and a Lorentzian
    broadening $\eta/|t|=5\times10^{-4}$.
    }
    \label{fig:single_twin_ldos_full}
\end{figure*}

\subsection{Relation to the low-temperature microscopic calculation}

The GL analysis identifies five important pieces of the twin-boundary
problem.  First, the reversal of the orthorhombic field changes the preferred
real relative phase by $\pi$ across the twin.  Second, weakening of the
relative-phase restoring force can generate a phase length
$\xi_\theta$ much larger than an ordinary gap coherence length.  Third, the
two coupled amplitudes possess two collective recovery lengths
$\xi_{\mathrm{short}}$ and $\xi_{\mathrm{long}}$, and any individual gap
component is generally a superposition of these modes.  Fourth, the
relative-phase texture couples nonlinearly to the amplitudes and can generate
an amplitude response with length $\xi_\theta/2$
(Appendix~\ref{app_gl_nonlinear}).  Fifth, in the tetragonal limit the
relative-phase mode becomes the imaginary $s$-wave fluctuation of the pure
$d$-wave state, $\xi_\theta\rightarrow\xi_{sI}$
[Eq.~\eqref{eqn:appc_tetragonal_phase_length}], which links the twin-boundary
phase response to the impurity-line response.

These results provide the interpretation used for the microscopic profiles
in the main text.  The two-exponential analysis of the BdG/ERGF data is not
intended to assign separate coherence lengths to the onsite and bond order
parameters.  Rather, $\xi_{\mathrm{long}}$ represents the slowest spatial
mode that has appreciable weight in the observable being fitted, while the
shorter contribution describes the faster recovery component close to
the twin.  The relative signs of these
contributions determine whether the profile approaches its bulk value
monotonically or develops an overshoot.

\begin{figure*}[t]
    \centering
    \includegraphics[width=0.95\textwidth]{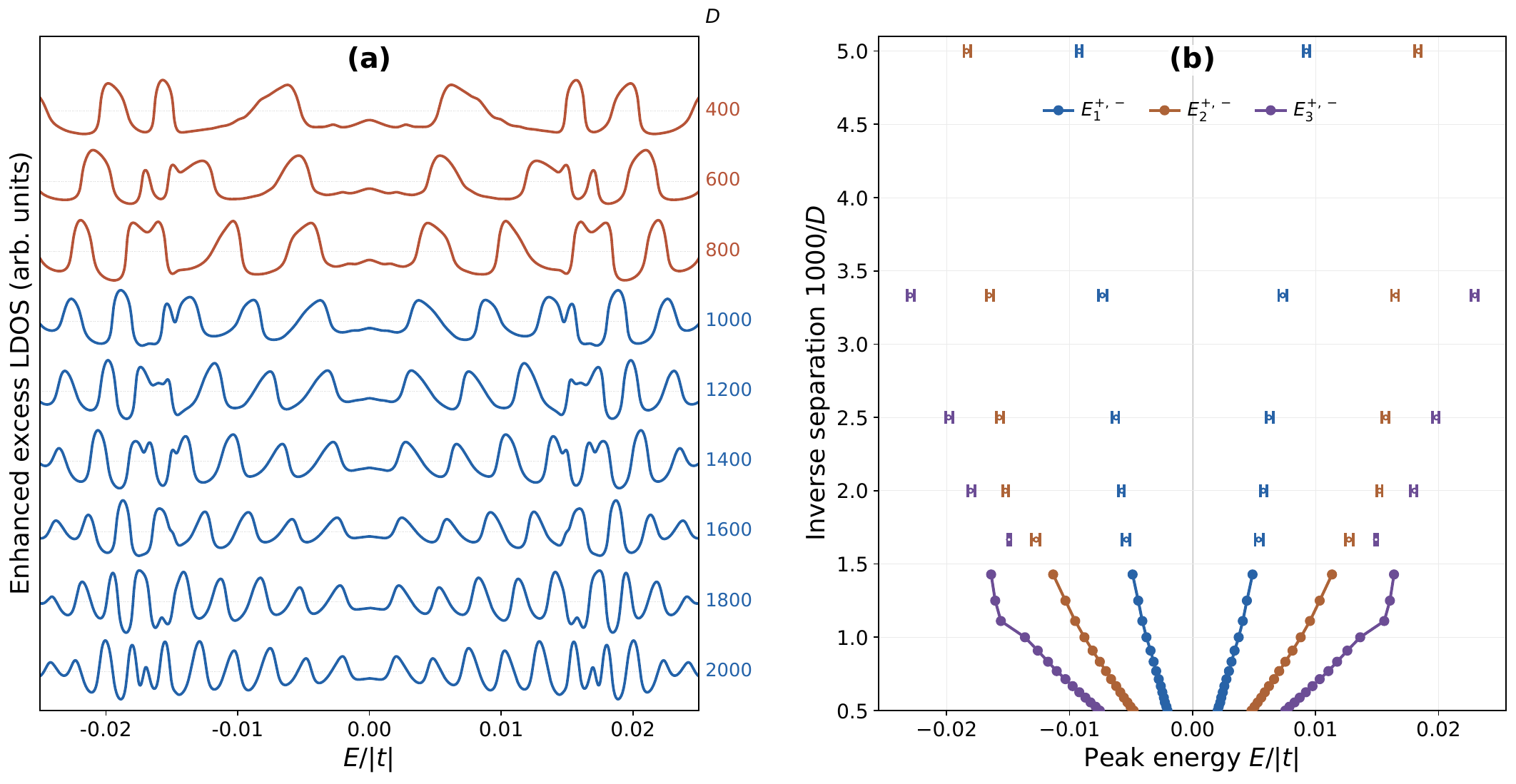}
    \caption{Evolution of the midpoint quasiparticle spectrum
with separation $D$ between two parallel (110)
twin boundaries for $|V_d|/|t|=0.75$.
(a) Bulk-subtracted midpoint LDOS,
$\delta N(E,D)=N_{\mathrm{mid}}(E,D)-N_B^{\mathrm{bulk}}(E)$,
where $N_B^{\mathrm{bulk}}(E)$ is the LDOS of the
homogeneous central domain. Spectra are shown for
$D=400$--$2000$ two-sublattice unit cells in steps
of 200. The red ($D<1000$) and blue ($D\geq1000$)
curves are distinguished solely for visual clarity.
To enhance the oscillatory structure, each spectrum
is transformed using
$\operatorname{asinh}[\delta N(E,D)/N_0]$,
with $N_0=0.006/|t|$, normalized to its maximum
absolute transformed value in the displayed energy
window, and vertically offset by a constant amount.
This transformation preserves peak positions
but not relative spectral intensities.
(b) Positions of the first three resolved maxima
on either side of zero energy, $E_i^+$ and $E_i^-$
($i=1,2,3$), plotted against inverse twin separation
$1000/D$ for $D=200$--$2000$.
The maxima are extracted independently from the
positive- and negative-energy portions of the
untransformed, bulk-subtracted LDOS and indexed
in order of increasing absolute energy.
For $D<700$, open symbols indicate less certain
peak assignments, with horizontal bars representing
local peak-width estimates rather than statistical
uncertainties. Lines connect maxima of the same
index for $D\geq700$ and serve as guides to the eye.
The spectra are calculated using $N_{k_y}=6400$
and $\eta/|t|=0.0005$. 
    }
    \label{fig:two_twin_spectral_evolution}
\end{figure*}

The GL coefficients above are not used to calculate the numerical
low-temperature lengths.  The BdG/ERGF equations determine the complete
self-consistent state at $T=0$, and the lengths are extracted directly from
those profiles.  The role of the GL analysis is instead to show why several
spatial scales are expected in a coupled $s$--$d$ system and why one of them
can become anomalously long when either an amplitude mode or the
relative-phase mode becomes soft.

\begin{table}[t]
\centering
\caption{Coefficients of the short- and long-range contributions to the
onsite-$s$ amplitude recovery,
$\delta S(r)=A_{\rm short}e^{-r/\xi_{\rm short}}
+A_{\rm long}e^{-r/\xi_{\rm long}}$,
for the representative fits shown in Fig.~\ref{fig:coherence_fit_diagnostics}.
The opposite signs at $|V_d|/|t|=0.73$ and $0.75$ produce the
nonmonotonic recovery, whereas the same-sign contributions at
$0.80$ and $0.85$ give a monotonic approach to the bulk value.
For $|V_d|/|t|=0.85$, the longer contribution characterizes the
resolved intermediate-distance profile rather than a separately
resolved asymptotic amplitude mode.}
\label{tab:amplitude_weights}
\begin{tabular}{c c c c}
\hline\hline
$|V_d|/|t|$
&
$A_{\rm short}$
&
$A_{\rm long}$
&
$\mathrm{sgn}(A_{\rm short}A_{\rm long})$
\\
\hline
0.73 & $-1.009\times10^{-3}$ & $+9.888\times10^{-4}$ & $-$ \\
0.75 & $-1.463\times10^{-3}$ & $+3.598\times10^{-4}$ & $-$ \\
0.80 & $-2.002\times10^{-3}$ & $-1.151\times10^{-3}$ & $+$ \\
0.85$^\dagger$ & $-2.78\times10^{-3}$ & $-1.35\times10^{-3}$ & $+$ \\
\hline\hline
\end{tabular}
\end{table}

\section{Extraction of the recovery lengths}
\label{app_coherence}

The recovery lengths shown in Fig.~\ref{fig:coherence_scales} are obtained
directly from the converged ERGF profiles.  We analyze the recovery of the
onsite $s$-wave amplitude and of the relative phase away from the twin
boundary.

The long-distance profiles generally contain more than one spatial scale.
For each structural branch $b=L,R$, we therefore fit the resolved part of
the profile to the two-exponential form of
Eq.~\eqref{eqn:main_coherence_fit}, where $r$ is the distance from the twin.  The two decay lengths are common
to the two sides of the twin, while the asymptotic value $B_b$ and the two
amplitudes are allowed to differ between the structural branches.  Allowing
$B_b$ to vary avoids fixing the asymptotic value from a separate bulk
calculation.

The fit is performed only over the part of the profile that is clearly
resolved above the numerical convergence floor.  To check that the extracted
lengths do not depend sensitively on a particular choice of fitting interval,
we repeat the fit while varying the inner and outer limits of this interval.
We retain the range of fitting windows over which the decay lengths remain
stable and the two structural branches give consistent results.

The quantity quoted as the recovery length in the main text is the longer
scale, $\xi\equiv\xi_{\rm long}$,
since this determines the asymptotic recovery far from the twin.  The central
value shown in Fig.~\ref{fig:coherence_scales} is the median obtained from
the stable set of fitting windows, while the error bar shows the corresponding
16th--84th percentile range.

As shown in Table~\ref{tab:amplitude_weights}, for the onsite $s$-wave amplitude at the lower values of $|V_d|$, the two
exponential contributions can have opposite signs.  Their partial
cancellation produces the broad nonmonotonic overshoot visible in the
real-space profiles.

At larger $|V_d|$ the recovery is much more localized
near the twin.  The same fitting procedure applied to the relative phase
reveals a longer-ranged phase recovery over the full parameter range.

In Fig.~\ref{fig:coherence_fit_diagnostics} we show representative fits.  The
points are the ERGF data and the solid curves are the fitted profiles from
Eq.~\eqref{eqn:main_coherence_fit}.  The agreement over the resolved tail,
together with the stability under changes of the fitting interval, provides
the numerical check on the recovery lengths quoted in the main text.

\section{Extended-energy LDOS near the twin boundary}
\label{app:extended_ldos}
Figure~\ref{fig:single_twin_ldos_full} presents the
local density of states over the extended energy range
$-0.08 \leq E/|t| \leq 0.08$ for the four pairing
strengths considered in the main text.
The spectra are obtained from the same self-consistent
single-twin solutions used in
Fig.~\ref{fig:single_twin_ldos}, with the same
transverse momentum mesh and spectral broadening.
The extended energy window resolves the two
superconducting coherence peaks of the homogeneous
domains, both of which shift to higher energies
with increasing $|V_d|$.
In the calculated spectra immediately adjacent
to the twin, these two peaks are replaced by a broad
maximum at an intermediate energy.
The twin boundary thus modifies the spectral weight
not only at low energies but also in the vicinity
of the bulk superconducting coherence peaks.

\section{Two-twin spectra}
\label{app:two_twin_spectra}
The maxima tracked in Fig.~\ref{fig:two_twin_spectral_evolution}(b) are features of the local quasiparticle spectral density rather than identified poles associated with isolated twin-boundary bound states. In a multichannel superconducting system, the energy dependence of these maxima can reflect interference between propagating quasiparticle contributions together with the underlying superconducting spectral structure. We therefore use their separation dependence to characterize the interference pattern without assigning the individual maxima to discrete bound-state branches.

Interestingly, in Fig.~\ref{fig:two_twin_spectral_evolution}, the peak positions extracted independently on the positive- and negative-energy sides agree in absolute energy within the numerical energy-grid resolution for all twin separations. Although the electron LDOS is not exactly particle-hole symmetric, the oscillatory contribution
to the midpoint LDOS is predominantly even in energy.

\bibliography{ref}
\end{document}